\documentclass[referee,sn-nature]{sn-jnl}

\usepackage{graphicx}%
\usepackage{multirow}%
\usepackage{amsmath,amssymb,amsfonts}%
\usepackage{amsthm}%
\usepackage{mathrsfs}%
\usepackage[title]{appendix}%
\usepackage{xcolor}%
\usepackage{textcomp}%
\usepackage{manyfoot}%
\usepackage{booktabs}%
\usepackage{algorithm}%
\usepackage{algorithmicx}%
\usepackage{algpseudocode}%
\usepackage{listings}%
\usepackage{rotating}
\usepackage{upgreek}

\usepackage{geometry}
\newcommand{\apj}{Astrophys. J.}   
\newcommand{\apjl}{Astrophys. J. Lett.}   
\newcommand{\apjs}{Astrophys. J. Suppl. Ser.}   

\newcommand{\aap}{Astron. Astrophys.}   

\newcommand{\mnras}{Mon. Not. R. Astron. Soc.}   

\newcommand{\pasp}{Publ. Astron. Soc. Pac.}   

\newcommand{\nat}{Nature} 

\newcommand{\araa}{Annu. Rev. Astron. Astrophys.}   

\newcommand{\icarus}{Icarus}   

\newcommand{\apss}{Astrophys. Space Sci.}   

\newcommand{\jqsrt}{J. Quant. Spectrosc. Radiat. Transf.} 

\theoremstyle{thmstyleone}%

\theoremstyle{thmstyletwo}%

\theoremstyle{thmstylethree}%

\begin{document}

\title[Benzonitrile in Prestellar Core]{Detection of the aromatic molecule benzonitrile towards an accreting prestellar core}


\author[1]{{\fnm{Samantha} \sur{Scibelli}}\email{sscibell@nrao.edu} }

\author[2]{\fnm{Paola} \sur{Caselli}}

\author[1]{\fnm{Ci} \sur{Xue}}

\author[2]{\fnm{Silvia} \sur{Spezzano}}

\author[3]{\fnm{Judit} \sur{Ferrer Asensio}}

\author[4]{\fnm{Andrés} \sur{Megías}}

\author[4]{\fnm{Izaskun} \sur{Jiménez-Serra}}

\author[5]{\fnm{Beatrice} \sur{Kulterer}}

\author[6]{\fnm{Anna} \sur{Punanova}}

\author[7]{\fnm{Danna} \sur{Qasim}}

\author[8,9]{\fnm{Giulia} \sur{Perotti}}

\author[10]{\fnm{Laurie} \sur{Chu}}

\author[11]{\fnm{Robin T.} \sur{Garrod}}

\author[12]{\fnm{Yancy} \sur{Shirley}}

\author[13]{\fnm{Anton I.} \sur{Vasyunin}}

\author[14]{\fnm{Yvonne} \sur{Pendleton}}

\author[1]{\fnm{Anthony} \sur{Remijan}}

\author[15,1]{\fnm{Brett} \sur{McGuire}}



\affil[1]{\orgname{National Radio Astronomy Observatory}, \orgaddress{\street{520 Edgemont Road}, \city{Charlottesville}, \postcode{22903}, \state{VA}, \country{USA}}}

\affil[2]{\orgname{Max-Planck-Institut für extraterrestrische Physik}, \orgaddress{\street{ Giessenbachstraße 1}, \postcode{85748}, \state{Garching}, \country{Germany}}}

\affil[3]{\orgdiv{RIKEN Cluster for Pioneering Research}, \orgaddress{\street{Wako-shi}, \city{Saitama}, \postcode{351-0198}, \country{Japan}}}

\affil[4]{\orgdiv{Centro de Astrobiología (CAB)}, \orgname{CSIC-INTA}, \orgaddress{\city{Carretera de Ajalvir}, \postcode{km 4, 28850}, \state{Torrejón de Ardoz}, \country{Spain}}}

\affil[5]{\orgdiv{Department of Astronomy}, \orgname{University of Virginia}, \orgaddress{\street{530 McCormick Rd}, \city{Charlottesville}, \postcode{22904}, \state{VA}, \country{USA}}}

\affil[6]{\orgdiv{Chalmers University of Technology}, \orgname{Onsala Space Observatory}, \orgaddress{\street{Observatorievägen 90}, \city{Råö, 439 92}, \state{Onsala}, \country{Sweden}}}

\affil[7]{\orgdiv{NOUR Laboratory, Southwest Research Institute}, \orgaddress{\street{San Antonio}, \state{Texas}, \country{USA}}}

\affil[8]{\orgdiv{Niels Bohr Institute}, \orgname{University of Copenhagen}, \orgaddress{\street{NBB BA2}, \city{Jagtvej, 155A, 2200}, \state{Copenhagen}, \country{Denmark}}}

\affil[9]{\orgdiv{Max-Planck-Institute für Astronomie}, \orgname{Königstuhl 17}, \orgaddress{\street{69117}, \city{Heidelberg}, \country{Germany}}}

\affil[10]{\orgdiv{Eureka Scientific}, \orgaddress{\street{2452 Delmer St.}, \city{Oakland}, \postcode{94602}, \state{CA}, \country{USA}}}

\affil[11]{\orgdiv{Department of Chemistry \& Astronomy}, \orgname{University of Virginia}, \orgaddress{\city{Charlottesville}, \postcode{22904}, \state{VA}, \country{USA}}}

\affil[12]{\orgdiv{Astronomy Department}, \orgname{The University of Arizona}, \orgaddress{\street{933 North Cherry Avenue}, \city{Tucson}, \postcode{85721}, \state{AZ}, \country{USA}}}

\affil[13]{\orgdiv{Research Laboratory for Astrochemistry}, \orgname{Ural Federal University}, \orgaddress{\street{Mira st. 19}, \city{Yekaterinburg}, \postcode{620002}, \country{Russia}}}

\affil[14]{\orgdiv{University of Central Florida}, \orgaddress{\street{4000 Central Florida Blvd}, \city{Orlando}, \postcode{32816}, \state{FL}, \country{USA}}}

\affil[15]{\orgdiv{Department of Chemistry}, \orgname{Massachusetts Institute of Technology}, \orgaddress{\city{ Cambridge}, \postcode{02139}, \state{MA}, \country{USA}}}







\maketitle

\textbf{Benzonitrile (c-C$_6$H$_5$CN) serves as an observationally convenient proxy for benzene, the six-membered carbon ring that is a fundamental building block for polycyclic aromatic hydrocarbons. 
Despite previous detections of benzonitrile in cold dark clouds as well as the observed survival of polycyclic aromatic hydrocarbons in protoplanetary disks, the physical and chemical processes that bridge interstellar aromatic chemistry to Solar System scales represent a critical missing link in our understanding of molecular inheritance. Here we report on the discovery and characterization of benzonitrile towards an intermediate object, the dynamically evolved prestellar core L1544, from high-resolution observations with the 100-m Green Bank Telescope. 
The redshifted line profiles are kinematically associated with the southern hydrocarbon peak of L1544 and trace the accreting envelope surrounding the contracting core.
Comparing benzonitrile abundances across sources reveals that the presence of aromatic chemistry is determined not by the evolutionary stage of the object itself but by the inventory of large carbon-chain molecules in the surrounding environment. We then hypothesize that this aromatic material probed in dark clouds may be directly incorporated into forming planetary systems through dynamical processes, such as accretion or infall, from core envelopes.
}

\noindent
\backmatter

Molecules within the interstellar medium (ISM)  serve as important reservoirs of primordial elements and are used to probe the chemical and physical conditions of the environments in which they reside. Today, about 350 molecules have been detected in the ISM or in circumstellar shells (\cite{2022ApJS..259...30M}; \href{https://cdms.astro.uni-koeln.de/classic/molecules}{CDMS}). Many of the new additions identified via rotational spectroscopy in the radio regime are aromatic and cyclic molecules with unique relevance to terrestrial organic chemistry, which itself is dominated by five- and six-membered rings that serve as building blocks of far more complex organic molecules and biological compounds (e.g., \cite{2007PNAS..10417272R, 2026Icar..45617134Y}). One such aromatic molecule of biological importance is benzonitrile, c-C$_6$H$_5$CN, which has already been detected in the ISM via radio observations \citep{2018Sci...359..202M}. When in the presence of the CN radical, benzonitrile has been shown to be a tracer of benzene, C$_6$H$_6$  (e.g., \cite{2020ApJ...891L..41C}), which is `invisible' in the radio regime because it cannot be detected through rotational spectroscopy due to its lack of a permanent dipole moment. In the near-infrared, however, the presence of C$_6$H$_6$, as well as other hydrocarbons like C$_2$H$_2$ and C$_4$H$_2$, have now been directly detected with the James Webb Space Telescope towards, for example, the inner regions of protoplanetary disks,  revealing how active carbon-chain chemistry is important for shaping the formation of developing planets (e.g., \citep{2025A&A...699A.194A}). 

Benzene represents the simplest aromatic ring structure and serves as a fundamental building block from which larger polycyclic aromatic hydrocarbons (PAHs) can form. PAHs are widely believed to be responsible for the unidentified infrared bands that dominate the 3-$\upmu$m to 20-$\upmu$m spectra in our own Galaxy (e.g., \citep{2004ApJ...617L..65P}) and external galaxies (e.g., \citep{2020ApJ...905...55L}). PAHs are thought to account for 10\%-25\% of the carbon in the ISM (see \citep{2008ARA&A..46..289T} and references therein), and infrared observations of hydrocarbon absorption bands demonstrate that aromatic carbonaceous dust is abundant in the diffuse ISM (e.g., \cite{2025ApJ...992....8P}).
PAHs are also currently being studied in detail with JWST in order to trace diverse environments and star formation rates in galaxies across cosmic time (e.g., \citep{2023ApJ...944L...7S, 2025A&A...694A..84L}). 

\begin{figure}[tbh]
\centering
\includegraphics[width=0.9\textwidth]{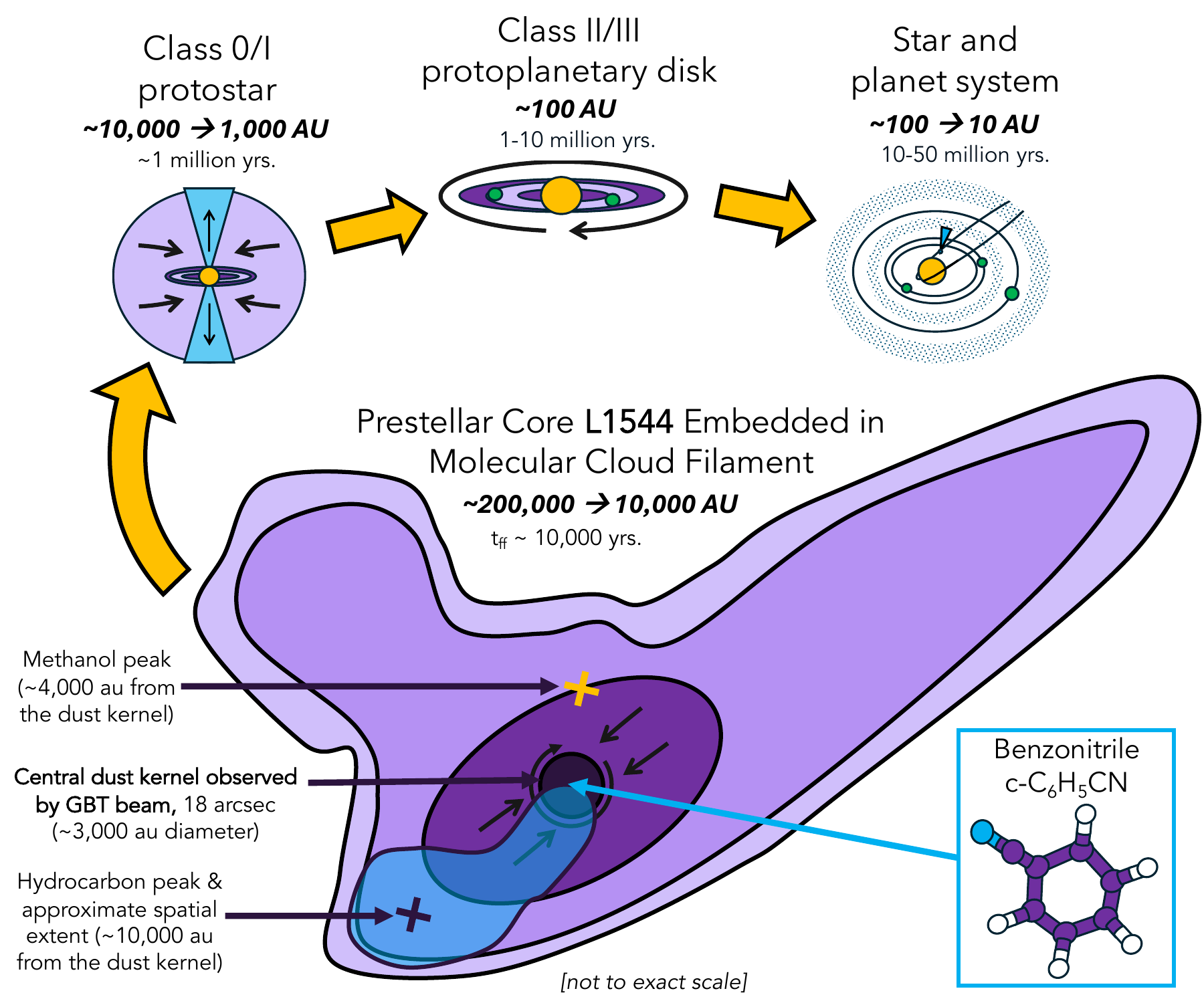}
\caption{Graphical representation of the structure of L1544. The core is embedded within an extended molecular cloud filament. Shown are the central dust kernel \citep{2019ApJ...874...89C, 2022ApJ...929...13C} and the methanol and and hydrocarbon peaks \citep{2016A&A...592L..11S, 2017A&A...606A..82S}. The dark purple oval where the dust kernel sits represents approximately the 80-90\% contour of the dust peak, and the medium purple and light purple elongated contours represent approximately the 25\% and 20\% contour levels, respectively, of the dust peak.
L1544 is in the prestellar stage. Its free-fall time $t_\mathrm{ff}$ is $\sim$10,000 years for a central density of $\sim$1$\times 10^7$\,cm$^{-3}$. It will soon go on to the next stages of star and planet formation, also depicted here graphically. The presence of benzonitrile toward the central dust kernel of L1544 is kinematically linked to the hydrocarbon peak and suggests that this aromatic chemistry may be directly incorporated into this molecular core from the larger contracting envelope. 
}\label{fig:schematic}
\end{figure}

The building blocks of PAH chemistry have been explored through a combination of laboratory studies and deep radio observations toward the starless core TMC-1, which has unlocked a treasure trove of other large cyclic species including ethynyl cyclopropenylidene (c-C$_3$HCCH; \cite{2021A&A...649L..15C}), cyclopentadiene (c-C$_5$H$_6$; \cite{2021A&A...649L..15C}), indene (c-C$_9$H$_8$; \cite{2021ApJ...913L..18B, 2021A&A...649L..15C}), cyano derivatives of acenaphthylene, C$_{12}$H$_{8}$ (i.e., 1- and 5-C$_{12}$H$_7$CN; \cite{2024A&A...690L..13C}), phenalene (c-C$_{13}$H$_{10}$; \cite{2025A&A...701L...8C}), cyanocoronene (C$_{24}$H$_{11}$CN; \cite{2025ApJ...984L..36W}), as well as the isomers 2-cyanopyrene, and 4-cyanopyrene (2-CN–C$_{16}$H$_9$ and 4-CN–C$_{16}$H$_9$, respectively; \cite{2025NatAs...9..262W}). We also know that, at least for benzonitrile, this aromatic chemistry should be widespread since it has been detected in several other low-mass starless and low-luminosity sources \citep{2021NatAs...5..181B,2023A&A...677L..13A} as well as toward Galactic Center clouds \citep{2026A&A...712A.128R}. These detections suggest that benzonitrile is widespread in the earliest stages of star formation and motivate the need for more detailed studies at higher spectral and spatial resolution that may pinpoint whether or not this aromatic chemistry could be incorporated into forming stars and planets.

In this work, we detected benzonitrile at the central dust peak of prestellar core L1544, and we were able to resolve the kinematics of the emission in a highly localized beam (Figure\,\ref{fig:schematic}). We found that the emission corresponds to the redshifted hydrocarbon peak surrounding the core, suggesting that the aromatic chemistry is associated with the contracting envelope material of L1544. Located in the Taurus molecular cloud at a distance of $\sim$$170$\,pc \citep{2019A&A...630A.137G}, L1544 has been the subject of extensive chemical and physical modeling, which has led to tight constraints on its structure (e.g., \cite{2014A&A...569A..27B, 2017A&A...606A..82S, 2022ApJ...941..168R, 2025ApJ...990..163B}). Dynamically evolved, we know that L1544 is on its way to becoming a protostar and eventually a mature planetary system (see Figure\,\ref{fig:schematic}) due to its well-characterized infall motions and high central density $\geq$$10^7$\,cm$^{-3}$ \citep{2007A&A...470..221C, 2019ApJ...874...89C}. At its center, L1544 is also chemically evolved, with considerable CO freeze-out ($> 90$\%; \cite{1999ApJ...523L.165C}) and enhanced deuteration (NH$_2$D/NH$_3$ = $0.5\pm0.2$; \citep{2007A&A...470..221C}).

\begin{figure}[tbh]
\centering
\includegraphics[width=0.9\textwidth]{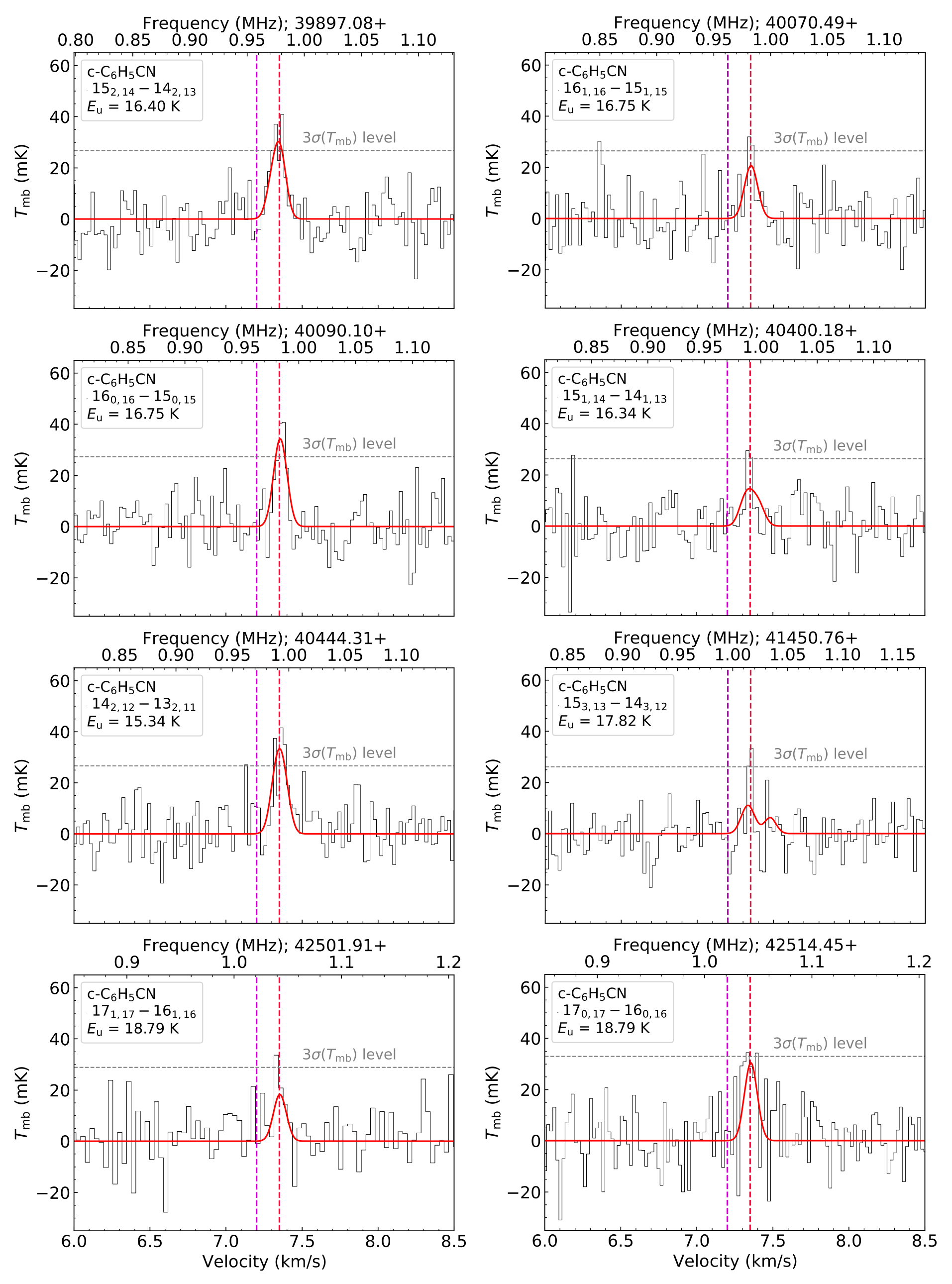}
\caption{Eight individual benzonitrile transitions have been detected with confidence ({S/N($T_\mathrm{mb}$)} $\geq 3\sigma$) toward L1544 with the GBT. All spectra were hanning smoothed by two channels, representing a spectral resolution of $\Delta$v $\sim$ 0.02 km\,s$^{-1}$, to increase the S/N. In each panel, the detection limit threshold of 3$\sigma$($T_\mathrm{mb}$) is plotted as a grey horizontal line. The purple and red vertical dashed lines are at the systemic velocity of L1544,  $v_\mathrm{LSR} = 7.2$\,km\,s$^{-1}$, and at the red-shifted velocity of $v_\mathrm{LSR} = 7.35$\,km\,s$^{-1}$, respectively. Overlaid with the red curves is the modeled LTE fit from \texttt{molsim} .}\label{fig:spectra}
\end{figure}

Because of the well known physical form of L1544 and its evolved state, as well as previously identified rich complex chemistry toward multiple positions within the core (e.g., \citep{2016ApJ...830L...6J, 2023ApJ...944..208B}), it has become the target of the GBT L1544 Unbiased Complex Organics SurvEy (GLUCOSE; Projects GBT22A-435 and GBT24B-077; PI: Scibelli). GLUCOSE observations are taken at the dust peak of L1544 (RA, DEC (J2000); 5:04:17.21, +25:10:42.8) with the 100-m Robert C. Byrd Green Bank Telescope (GBT) in West Virginia and, once completed, will span $\sim 36 - 46$\,GHz in frequency bandwidth (Ka- and Q-band). The VErsatile GBT Astronomical Spectrometer (VEGAS) back end \citep{2015ursi.confE...4P} uniquely provides a high resolution of 1.4\,kHz, or $\sim$0.01 km\,s$^{-1}$ at these frequencies (see Extended Data Figure\,\ref{fig:resolution}). GLUCOSE takes advantage of previous spectral line surveys carried out on the GBT, i.e., GOTHAM \citep{2020ApJ...900L..10M} and ARKHAM \citep{2021NatAs...5..181B}, by utilizing both the observing and reduction scripts from these programs. The combined spectrum used in this study was collected and reduced from up to the April 2025 observing run, where $\sim$4\,GHz of the desired bandwidth (plus $\sim$$1$\,GHz of calibration data) had been completed. Further description of the observations and data reduction is presented in the Methods. A more detailed survey paper with an overview of the observational setup and data reduction specifics is forthcoming. 

\begin{figure}[tbh]
\centering
\includegraphics[width=1\textwidth]{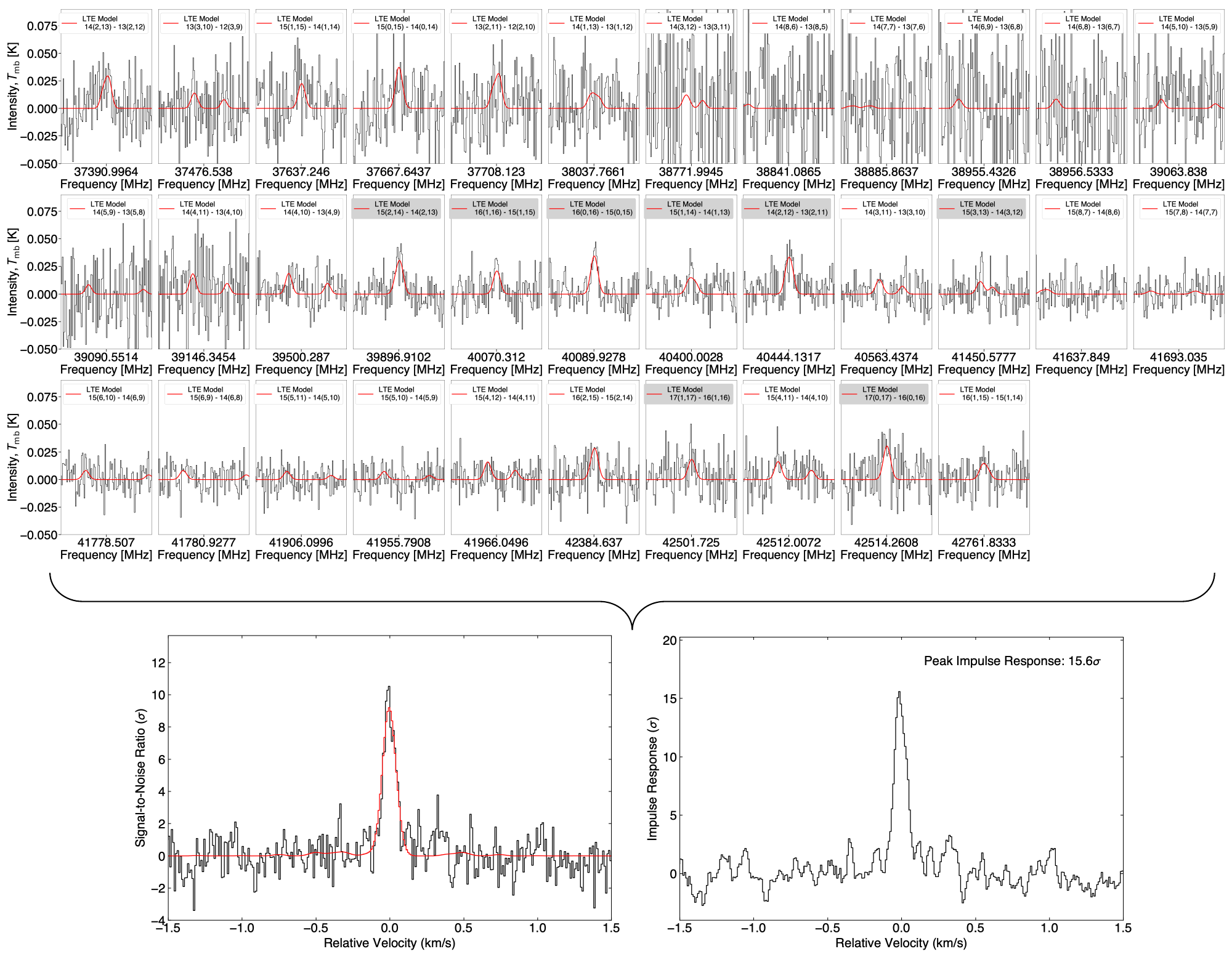}
\caption{{The 34 transitions ($>1$\,mK bright) observed across the bandwidth (37170 -- 43015 MHz) used to construct a velocity-stacked spectra of benzonitrile. The data have been uniformly sampled to a resolution of 0.02\,km s$^{-1}$. The spectra with grey-background labels are the eight individual benzonitrile transitions with S/N$(T_\mathrm{mb}) > 3\sigma$. In each panel, the best-fitting LTE model is overlaid on the individual and stacked spectra in red. Bottom left: the intensity scale of the stack spectra is the S/N of the response function when centered at the local-standard-of-rest velocity v$_\mathrm{LSR}$ = 7.35\,km\,s$^{-1}$. Bottom right: the impulse response, which is the minimum significance for the detection, is calculated to be 15.6$\sigma$ (see \cite{2021NatAs...5..188L} for details).
} }\label{fig:stack}
\end{figure}

In total, eight individual benzonitrile transitions were identified toward L1544 with confidence ({$\geq3\sigma(T_\mathrm{mb})$}; Figure\,\ref{fig:spectra} and Table\,\ref{tab:specparams}). However, more than two dozen additional lines wer marginally detected, which we use later in our line modeling (see Figure\,\ref{fig:stack} and Extended Data Figure\,\ref{fig:full_LTE_model}). For a beam at 40\,GHz this corresponds to 18\,arcsec or $\sim$3,000\,au, and it is roughly the size of the central dust kernel of L1544 (see Figure\,\ref{fig:schematic}), which was resolved by high resolution Atacama Large Millimeter/submillimeter Array (ALMA) 1.3\,mm continuum observations (\cite{2019ApJ...874...89C, 2022ApJ...929...13C}). Perhaps most notable about these detections is the precise local-standard-of-rest velocities $\mathrm{v}_{LSR}$ and extremely narrow linewidths. For reference, the aggregate linewidth for benzonitrile across all four velocity components in TMC-1 was observed to be $0.4$\,km\,s$^{-1}$ \citep{2018Sci...359..202M}. Toward L1544 we detect transitions up to an order of magnitude narrower, ranging from two to ten channels across, which correspond in velocity units to $\sim 0.02-0.11$\,km\,s$^{-1}$ (note these transitions are even blended with other hyperfine components; see Table\,\ref{tab:specparams}). While narrow lines ($\sim$0.1\,km\,s$^{-1}$) have been observed before in L1544 for other molecules from higher frequency observations (e.g., \cite{2022A&A...665A.131L}), resolving anything narrower is a challenge for most millimeter facilities with back ends tens of kilohertz (a few $\times$ 0.1 km\,s$^{-1}$) in resolution. GLUCOSE observations are able to kinematically resolve large carbon-chains toward the central dust peak of L1544. We report in Table \,\ref{tab:specparams} the observed peak line intensity, $T_\mathrm{mb}$, the corresponding noise level, $\sigma(T_\mathrm{mb})$, the integrated intensity, I($T_\mathrm{mb}$), and its associated uncertainty, $\sigma(\mathrm{I})$, for each of the individually detected transitions of benzonitrile.

A better estimate for the aggregate line parameters was made through line modeling. For consistency we used the same local thermodynamic equilibrium (LTE) radiative transfer procedure done on both the GOTHAM and ARKHAM datasets, in which a Markov Chain Monte Carlo (MCMC) approach was employed to explore parameter space using the full observed spectrum. In this procedure we determined not only a linewidth from the full-width at half-maximum (FWHM) and local-standard-of-rest velocity ($v_\mathrm{LSR}$), but also the column density ({$N_\mathrm{col}$}), excitation temperature ($T_\mathrm{ex}$), and source size ($\theta_\mathrm{src}$) that best reproduced the observations (see the Methods section and Extended Data Figure\,\ref{fig:MCMC} for specifics). We note that in using this method, we were also able to produce a spectral stack of benzonitrile by combining the positions of all the line transitions in our observed bandwidth. In this method, benzonitrile is detected at $>10\sigma$ in both the velocity-stacked spectra and peak impulse response of the stack (see bottom panels of Figure\,\ref{fig:stack}). The best-fitting model produced a linewidth of $0.092^{+0.012}_{-0.010}$\, km\,s$^{-1}$ and a $v_\mathrm{LSR} =7.354^{+0.004}_{-0.004}$\, km\,s$^{-1}$ ({see Extended Data }Table\,\ref{tab:modelparams}).

The precise $v_\mathrm{LSR}$ is intriguing because this velocity corresponds to the redshifted peak of smaller and brighter carbon-chain molecules detected toward L1544, such as those in the cyanopolyyne family (HC$_3$N, HC$_5$N, HC$_7$N, and HC$_9$N; \cite{2023ApJ...944..208B}), and corresponds spatially with the southern region of the core. This connection was made possible by extensive single-dish spatial mapping of simpler species that show several distinct molecular `peaks' toward L1544 that correspond to different families of molecules, namely, methanol and carbon-chain peaks (\citep{2014A&A...569A..27B, 2016A&A...592L..11S, 2017A&A...606A..82S}; Figure\,\ref{fig:schematic}). While these regions are where molecular emission is brightest, mapping observations also show the presence of deuterated carbon-chains (such as c-C$_3$HD and c-C$_3$D$_2$) toward the central dust kernel \citep{2022A&A...664A.119G}. These previous observations provide evidence that carbon is still present in the gas-phase, even in the densest regions of the core where deuterium is enhanced. The carbon-chain peak of L1544 is offset by $\sim$10,000\,au to the south of the core, and while we do not cover this peak within our $\sim$3,000\,au beam, the $v_\mathrm{LSR}$ does increase in this direction (see Fig. B.1 in \cite{2016A&A...592L..11S}) from the systemic 7.2\,km\,s$^{-1}$ local-standard-of-rest velocity traced by denser gas tracers {(e.g., \citep{2005ApJ...619..379C})}. The red-shifted $v_\mathrm{LSR}$ of benzonitrile therefore suggests it is associated kinematically with this southern carbon-chain peak, while also being spatially distinct at the central dust kernel (Figure \,\ref{fig:schematic}).

This central core of L1544 sits inside an elongated envelope of gas $\sim$$0.5$\,pc in length with physical properties like those of the velocity-coherent filaments that are believed to aid in core formation via gravitational instability (e.g., \cite{2013A&A...554A..55H}). Previous observations of both the spatial distribution and velocity structure of $^{13}$CO (3-2) and C$^{18}$O (3-2), which trace filament structure, provided evidence that gas is being accreted toward the core along a filament (see \cite{2022ApJ...940..112K}). In \cite{2022ApJ...941..168R}, they also report that infall of material onto L1544 from a contracting envelope is needed to reproduce blue asymmetries in their optically thick HCO$^{+}$ (1-0) spectra. The contracting nature of L1544 is also consistent with measurements from \cite{2022Natur.601...49C} that show this magnetized envelope is supercritical. For several optically thin emission tracers another phenomenon is seen -- red asymmetries. This is especially prevalent in cyanopolyynes, as well as other carbon-chains, and is believed instead to be a consequence of an inhomogeneous distribution of gas within the beam, although both current chemical and radiative transfer models are still unable to fully explain the structure \citep{2023ApJ...944..208B, 2025MNRAS.544.4043G}.

In general, \cite{2022ApJ...940..112K} explains that the filament, envelope and core of L1544 are in a quiescent or `subsonic' state, such that their non-thermal velocity dispersion is smaller than or equal to the sound speed of the gas. From our GLUCOSE observations, we measure the non-thermal velocity dispersion for benzonitrile to be small, subsonic and comparable to the cyanopolyyne molecules HC$_5$N and HC$_7$N with similar molecular masses ($\sigma_\mathrm{nt_{benz}}$ $\sim 0.03$\,km\,s$^{-1}$ and $\sigma_\mathrm{nt_{cyano}}$ $\sim 0.03-0.04$\,km\,s$^{-1}$, respectively, assuming T$_\mathrm{kin} = 10$\,K; see the Methods section for details). It is known that the spatial distribution of cyanopolyyne emission extends across the full extent ($\sim20,000$\,au) of the core (e.g., \cite{2023ApJ...944..208B, 2026A&A...706A.244G}). Furthermore, recent observations with the Yebes 40m telescope reveal that benzonitrile is spatially present at the methanol peak of L1544 ($\sim$4,000\,au north-east of the dust peak{; Figure\,\ref{fig:schematic}}), although the larger beam (36-55\,arcsec) and poorer spectral resolution of those observations ($\Delta v \sim$ 0.23-0.38\,km\,s$^{-1}$) make it impractical to speculate on the precise location of this emission (Centenera et al., \textit{in prep.}). Although, at present, we lack more detailed spatial information for benzonitrile in L1544, deep maps toward TMC-1 reveal that its distribution follows very well that of the cyanopolyyne emission \citep{2023A&A...674L...4C}. We, thus, inferred that this aromatic chemistry in L1544 is associated with a more elongated, accreting envelope.

\begin{figure}
\centering
\includegraphics[width=1.0\textwidth]{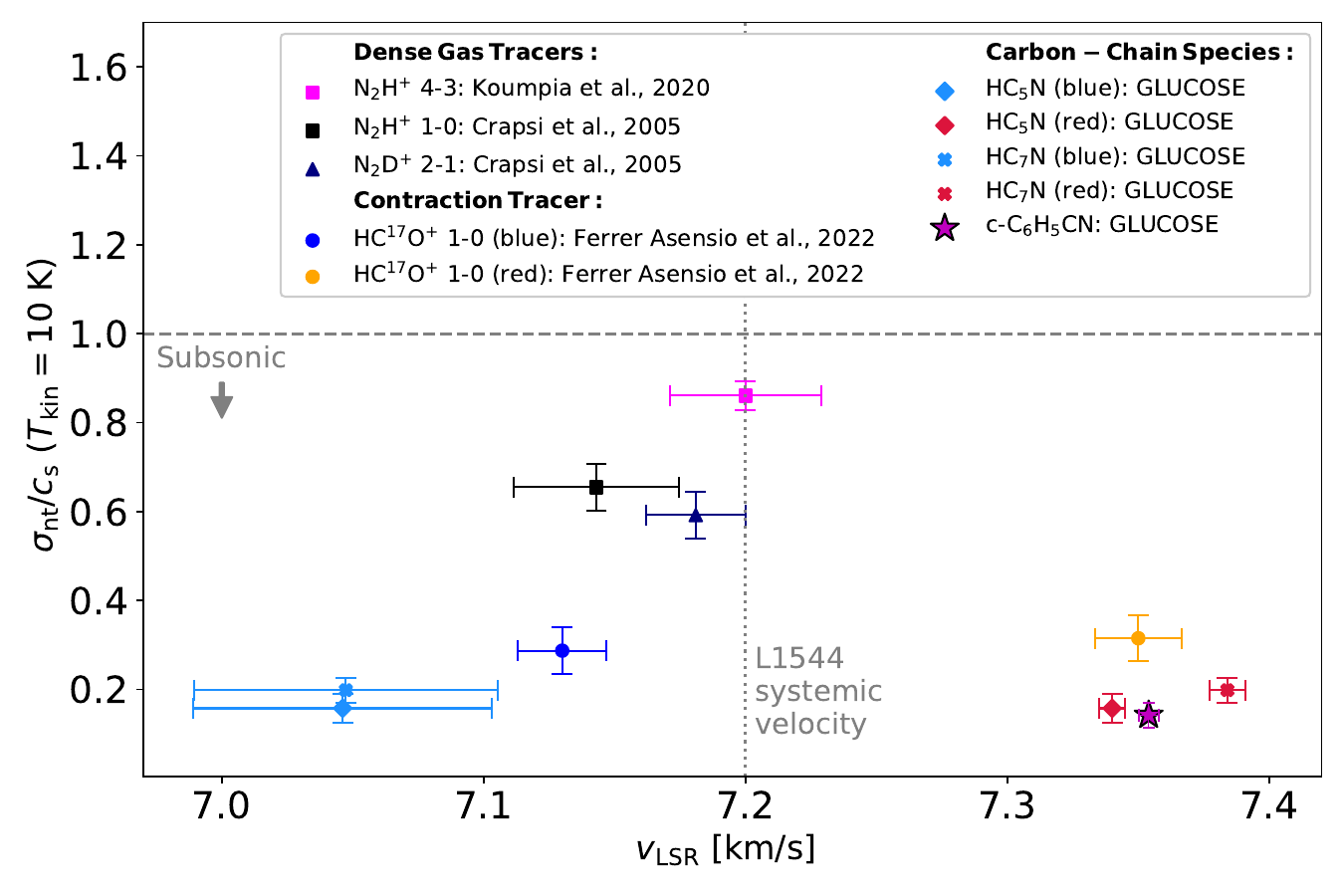}
\caption{The ratio of non-thermal velocity dispersion $\sigma_\mathrm{nt}$ to the sound speed $c_\mathrm{s}$ assuming a gas temperature $T_\mathrm{kin} = 10$\,K versus the local-standard-of-rest velocity $v_\mathrm{LSR}$ for different molecular species. We include only a select number of measurements for clarity. All were taken toward the dust peak of L1544. GLUCOSE data points for HC$_5$N, HC$_7$N and c-C$_6$H$_5$CN use the modeled linewidths and $v_\mathrm{LSR}$ values derived from the MCMC fitting using all available transitions.  These measurements are represented by the 50th percentile and the errors by the 16th and 84th percentiles (see Extended Data Table\,\ref{tab:modelparams} and \ref{tab:modelparams_HCXN}). Also shown are observational measurements of distinct transitions of dense gas tracers, i.e., N$_2$H$^{+}$ 4-3 \citep{2020A&A...643A..61K}, N$_2$H$^{+}$ 1-0 and N$_2$D$^{+}$ 2-1 \citep{2005ApJ...619..379C}, and the `contraction tracer' HC$^{17}$O$^{+}$ 1-0 \citep{2022A&A...667A.119F}. For these literature measurements, the linewidth error was taken directly from their reported values; however, we assumed an error in $v_\mathrm{LSR}$ based on 1/2 of the observed spectral resolution. Because we assume for each tracer $T_\mathrm{kin} = 10$\,K, there is additional uncertainty on the y-axis not shown (see Methods section for the non-thermal linewidth analysis).  }\label{fig:vlsr}
\end{figure}

To further trace the cyanopolyyne distribution in L1544, we used the high resolving power of the GLUCOSE observations to perform our own velocity dispersion analysis on several transitions of HC$_5$N and HC$_7$N (listed in Extended Data Table\,\ref{tab:hcXnspectra}) which, again, are the most closely matched in mass to c-C$_6$H$_5$CN. We resolved two separate velocity peaks at $\sim$7.0\,km\,s$^{-1}$ and $\sim$7.3\,km\,s$^{-1}$ (independent from the hyperfine splitting of the molecules), which we labeled as the blueshifted and redshifted components, respectively. The red-shifted component is clearly the brightest and most dominant (see Extended Data Figures\,\ref{fig:HC5N} and \ref{fig:HC7N}). We note that in \cite{2023ApJ...944..208B} they also observed towards L1544 this bright red-shifted asymmetry in HC$_5$N and HC$_7$N, finding two distinct emission peaks at 7.1 km\,s$^{-1}$ and 7.3 km\,s$^{-1}$, with the latter being 3 to 5 times brighter than the blueshifted peak. These observations were also taken with the GBT, but in a lower frequency band ($\sim8-15$\,GHz) and thus within much larger beam sizes ($\sim$48-90\,arcsec). In Figure\,\ref{fig:vlsr} we plot the ratio of the non-thermal velocity dispersion to the sound speed ($\sigma_\mathrm{nt}$/$c_\mathrm{s}$) {versus} the $v_\mathrm{LSR}$ and show that the redshifted components of each of the HC$_5$N and HC$_7$N lines indeed share similar non-thermal velocity dispersions and $v_\mathrm{LSR}$ values when compared with benzonitrile. We also note that other optically thin tracers of even denser gas also have asymmetric profiles and, for HC$^{17}$O$^{+}$ 1-0 in particular, this is modeled to be due to contraction of the core itself \citep{2022A&A...667A.119F}. Together, the redshifted components of these line profiles provide further evidence that the velocity component we detected for benzonitrile reflects contracting envelope material at the dust peak position, where carbon-chain molecules survive in the outer layers before freeze-out.

To quantify the benzonitrile column along the line-of-sight, we derived its column density and fractional abundance from the LTE radiative transfer and MCMC fit. The column density of benzonitrile toward the dust peak of L1544 is $5.94^{+2.74}_{-1.56} \times 10^{11}$\,cm$^{-2}$, at a $T_\mathrm{ex}$ of 7.11$^{+1.39}_{-1.08}$\,K, and corresponds to an abundance with respect to molecular hydrogen, H$_2$, of $8.20^{+3.78}_{-2.15} \times 10^{-12}$ (Table\,\ref{tab:comparison}). The low abundance, X(c-C$_6$H$_5$CN/H$_2$), of benzonitrile towards L1544 is comparable with protostellar sources in the literature (e.g., L483 and upper limit for L1527 from \cite{2023A&A...677L..13A}) due to the high column of H$_2$ we are peering through within our observed beam. Note that the protostars with benzonitrile detections, L483 and MC27, are surrounded by somewhat larger, dense and infalling envelopes of gas (e.g., see \cite{2000ApJS..131..249S} and \cite{2026ApJ..1001L...1T}, respectively) whereas for the L1527 protostar, where benzonitrile was not detected, its envelope is more compact and thus the single-pointing observations could be suffering from beam dilution. Still, it has been suggested that benzonitrile is more easily destroyed in the later stages of star formation \citep{2023A&A...677L..13A, 2026A&A...712A.128R}. This presents an apparent paradox. If aromatics are destroyed during the protostellar evolution, how do they later appear in protoplanetary disks, where PAH survival has been seen observationally (e.g.,\cite{2025A&A...699A.194A}) and experimentally (e.g., \cite{2025ApJ...994..155P}), as well as in primitive Solar System bodies, such as the asteroid Ryugu, where two-, three- and four-membered ring PAHs have been directly measured \citep{2023Sci...382.1411Z}? Our observations of prestellar core L1544, which is on the brink of collapse, suggests a resolution. Benzonitrile is present in the contracting envelope surrounding the dense kernel, where the high column density of the surrounding gas may shield it from photodestruction. In these envelope layers, which, perhaps, were carried inward with infalling gas, the aromatic chemistry could survive gravitational collapse and ultimately be incorporated into forming planetary systems.

For a further comparison, we calculated abundance ratios of benzonitrile normalized to its linear carbon-chain cyanopolyyne cousin, HC$_7$N (the results from separate MCMC analysis for both HC$_5$N and HC$_7$N are described in the Methods section and presented in Extended Data Table\,\ref{tab:modelparams_HCXN}, as well as corresponding corner plots in Extended Data Figures\,\ref{fig:MCMC_HC5N} and\,\ref{fig:MCMC_HC7N}).
Table\,\ref{tab:comparison} lists the c-C$_6$H$_5$CN/HC$_7$N ratios for all sources with benzonitrile detections. We found that ratios are similar, within a factor of $\sim4$, to what is found at the dust peak of L1544 ($0.151^{+0.135}_{-0.067}$). As discussed by previous authors (e.g., \cite{2023ApJ...944..208B}), the similarity in abundances are likely because the formation of cyanopolyyne chemistry is dominated by gas-phase reactions and the availability of carbon atoms (e.g., \cite{2024Ap&SS.369...34T}). Therefore, it is just the inventory of free carbon (liberated by processes such as UV illumination or cosmic-ray irradiation) rather than physical and evolutionary factors that set the cyanopolyyne abundance. Notably, the extrema in the c-C$_6$H$_5$CN/HC$_7$N abundance ratios from Table\,\ref{tab:comparison} are for the Galactic Center (GC) clouds G+0.693 and G+0.633, with ratios $\sim0.4-0.5$ \citep{2026A&A...712A.128R}, which is more than an order of magnitude higher than for the Lupus-1A dark cloud with a ratio of $\sim0.03$ \citep{2023A&A...677L..13A}. The Galactic Center clouds have levels of cosmic-ray ionization rates several orders of magnitude higher than those found in the Galactic disk (e.g., \citep{2024ApJ...965..149S}) and thus there are clearly local environmental effects at play that, for G+0.693 and G+0.633, increase the production of benzonitrile in comparison to HC$_7$N. Overall, that we see c-C$_6$H$_5$CN across evolutionary stages and cloud environments scaling with increasing abundance of the cyanopolyyne HC$_7$N (with ratios ranging within factors of $\sim10$) suggests that the surrounding cloud material is a more reliable indicator of the aromatic chemical inventory rather than the dynamical status of a core.

Our picture of star and planet formation has drastically changed over the last several years, diverging from a simple isolated hydrostatic core model with spherical collapse, to one complicated by asymmetries and infalling gas at envelope ($\sim$$10,000$\,au), core ($\sim$$1,000$\,au) and even protoplanetary disk scales ($\sim$$100$\,au; see \cite{2023ASPC..534..233P}). By kinematically linking the filament, contracting envelope and central core of L1544, we have demonstrated that a `multiscale' view of prestellar core anatomy and evolution is critical for tracing fundamental aromatic chemistry from the surrounding cloud to the onset of collapse. The potential for detecting benzonitrile, or other larger rings, toward protoplanetary disks or planetesimals is, therefore, very possible. The James Webb Space Telescope has already revealed abundant warm gas-phase hydrocarbons, including benzene, in the inner disks around low-mass stars \citep{2025A&A...699A.194A}, while ALMA has just confirmed the presence of the precursor species HC$_5$N in a Class II disk, TW Hya \citep{2026ApJ..1003L..30W}.While we have hypothesized that benzonitrile can survive the gravitational collapse from prestellar core to forming star and planetary system, future studies should also explore aromatic production and/or destruction efficiency across evolutionary stages. To truly verify if complex molecular species are seeded from the cloud stage and transferred or `inherited' to these next stages of planet formation, we highlight the need for a better understanding of both the kinematic and spatial distribution at all of these scales. 

In summary, we have unambiguously detected and characterized the detailed kinematics of the precursor PAH molecule benzonitrile toward the dust peak of the dynamically evolved prestellar core L1544, which we can say with confidence is an object that is expected to evolve into a protostar, disk and planetary system. These observations reveal that benzonitrile is associated with extended hydrocarbon emission known to peak in southern region of the core. We infer that benzonitrile could, therefore, be affiliated with gas accretion due to its connection with the larger-scale envelope around the contracting central core of L1544. However, future work to spatially resolve benzonitrile would help to confirm if accretion is indeed taking place and help trace the origin of the accreting material. Lastly, we compare this first detection of precursor PAH chemistry in a prestellar source with other benzonitrile and HC$_7$N abundances in a handful of protostellar sources and several dark clouds across a range of environments, finding L1544's content rather `typical' of other low-mass dark clouds. We suggest that the conditions of the surrounding cloud material is an important indicator of aromatic content and that to incorporate this chemistry into forming planetary systems, we may need to consider dynamical processes, such as accretion or infalling gas.
\newpage 


\begin{sidewaystable}
\caption{Individually identified benzonitrile transitions}\label{tab:specparams}
\setlength{\tabcolsep}{3pt}
\begin{tabular*}
{\textwidth}{@{\extracolsep\fill}lccccccccccccc}
\toprule%
 \multicolumn{2}{@{}c@{}}{Transition} & Frequency & $E_\mathrm{u}/k_\mathrm{B}$ & $A_\mathrm{ul}$ & $g_u$ & $T_\mathrm{mb}$$^1$ & $\sigma(T_\mathrm{mb})$ &  {S/N($T_\mathrm{mb}$)} & {$\mathrm{I}(T_\mathrm{mb})$} & {$\sigma(\mathrm{I})$} & {S/N(I)} \\ %
 $J'_{K_a, K_c} - J''_{K_a,K_c}$ & $F' - F''$ & [MHz] & [K] &  [s$^{-1}$]   & & [mK]  & [mK]  &  &  {[mK km s$^{-1}$]} & {[mK km s$^{-1}$]} & & \\
\midrule
  $15_{2,14}-14_{2,13}$ & $15-14$ & 39897.8853(12)  & 16.4 & 2.36E-06 & 155   &  \\
                        & $14-13$ & 39897.8863(11) & 16.4 & 2.36E-06 & 145   & 40.9 & 8.9 & 4.6 & 3.9 & 0.39 & 10
                        \\ %
                        & $16-15$ & 39897.8929(12) & 16.4 & 2.37E-06 & 165   &  \\  
$16_{1,16} - 15_{1,15}$ & $15-14$ & 40071.2912(14) & 16.8 & 2.44E-06 & 93 & & \\
                        & $16-15$ & 40071.2943(14) & 16.8 & 2.44E-06 & 99 &  32.0  & 8.8 & 3.6 & 1.7 & 0.38 & 4.6
                        \\
                        & $17-16$ & 40071.2974(15) & 16.8 & 2.45E-06 & 105 & & \\
$16_{0,16} - 15_{0,15}$ & $15-14$ & 40090.9071(14) & 16.8 & 2.44E-06 & 155& &     \\
                        & $16-15$ & 40090.9110(14)  & 16.8 & 2.44E-06 & 165 &  40.7 & 9.1 & 4.5 & 3.1 & 0.39 & 7.8
                        \\
                        & $17-16$ & 40090.9134(15) & 16.8 & 2.45E-06 & 175 &  \\
$15_{1,14} - 14_{1,13}$ & $14-13$ & 40400.9858(11) & 16.3 & 2.46E-06 & 87 & \\
                        & $16-15$ & 40400.9935(13) & 16.3 & 2.47E-06 & 99 & 29.5 & 8.8 & 3.4 & 1.6 & 0.38 & 4.2
                        \\ 
                        & $15-14$ & 40400.9995(12) & 16.3 & 2.46E-06 & 93 & \\
$14_{2,12} - 13_{2,11}$ & $13-12$ & 40445.1187(12) & 15.3 & 2.45E-06 & 135 & \\
                        & $14-13$ & 40445.1229(13) & 15.3 & 2.45E-06 & 145 & 41.5 & 8.9 & 4.7 & 3.8 & 0.38 & 9.8
                        \\
                        & $15-14$ & 40445.1272(13) & 15.3 & 2.47E-06 & 155 & \\
$15_{3,13} - 14_{3,12}$ & $15-14$& 41451.5805(12) & 17.8 & 2.60E-06 & 93 & \\
                        & $14-13$& 41451.5977(11) & 17.8 & 2.60E-06 & 87 & 33.5 & 8.7 & 3.8 & 1.2 & 0.38 & 3.3
                        \\ %
                        & $16-15$ & 41451.6031(12) & 17.8 & 2.61E-06 & 99 & \\

$17_{1,17} - 16_{1,16}$ & $16-15$ & 42502.7642(15) & 18.8 & 2.92E-06 & 99 & \\ 
                        & $17-16$ & 42502.7670(15) & 18.8 & 2.92E-06 & 105 & 33.7 & 9.6 & 3.5 & 2.3 & 0.42 & 5.6
                        \\
                        & $18-17$ & 42502.7697(16) & 18.8 & 2.93E-06 & 111 & \\
$17_{0,17}- 16_{0,16}$  & $16-15$ & 42515.3000(15) & 18.8 & 2.90E-06 & 165 &  \\
                        & $17-16$ & 42515.3032(15) & 18.8 & 2.92E-06 & 175 & 34.5 & 11.0 & 3.1 & 3.6 & 0.48 & 7.6 
                        \\
                        & $18-17$ & 42515.3055(16) & 18.8 & 2.93E-06 & 185 & \\                    
\botrule
\end{tabular*}
\footnotetext{Line parameters include quantum numbers, frequencies (in MHz), upper state energies, $E_\mathrm{u}/k_\mathrm{B}$, spontaneous emission coefficients, $A_\mathrm{ul}$, and upper state degeneracies, $g_u$ (see Methods for references). Observed parameters include $T_\mathrm{mb}$ as the main beam line brightness, $\sigma$($T_\mathrm{mb}$) as the standard deviation of the noise calculated in a line-free region of the spectrum, S/N($T_\mathrm{mb}$) as the signal-to-noise ratio of the line brightness divided by the 1$\sigma$ standard deviation in the noise level ($\sigma$), I($T_\mathrm{mb}$) as the integrated intensity over the line, $\sigma(\mathrm{I})$ as the uncertainty in that measurement and  S/N(I) as the signal-to-noise ratio of the integrated intensity to its associated uncertainty. The integrated intensity and uncertainty are calculated over a velocity range corresponding to the measured FWHM of the stacked data (FWHM = 0.11 km s$^{-1}$) where,\,$\sigma$(I) = $\sigma$($T_\mathrm{mb}$)$\sqrt{\frac{\mathrm{FWHM} \Delta v}{\sqrt{2 ln 2}}}$. The spectra were hanning smoothed by two channels and thus the spectral resolution, $\Delta$v, is set to 0.02 km\,s$^{-1}$. }
\footnotetext[1]{Observed peak value, which indicates the blended hyperfine components. $T_\mathrm{mb}$ is the peak value of the observed feature. }
\end{sidewaystable}

\begin{table}[tbh]
\caption{Benzonitrile column density and abundance comparisons}\label{tab:comparison}
\begin{tabular*}{\textwidth}{@{\extracolsep\fill}lccccccccccc}
\toprule%
Source & Type & N(c-C$_6$H$_5$CN) cm$^{-2}$ & X(c-C$_6$H$_5$CN/H$_2$) &  N(HC$_7$N) cm$^{-2}$& c-C$_6$H$_5$CN/HC$_7$N \\
\midrule
L1527$^{a}$ &  protostar & $<$6.5$\times 10^{10}$ & $<2.32\times10^{-12}$& 7.4$\pm1.2 \times 10^{11}$ & $<$0.088$\pm0.014$\\
L483$^{a}$ &  protostar &  1.7$\times 10^{11}$ & $4.25\pm0.85\times10^{-12}$& 2.2$\pm0.3 \times 10^{12}$ & 0.077$\pm0.011$\\
MC27$^{b}$ & VeLLO & 4.33$^{+0.37}_{-0.35} \times 10^{11}$ & 2.58$\pm0.25 \times 10^{-11}$ & 7.36$^{+0.07}_{-0.07} \times 10^{12}$ & 0.059$^{+0.005}_{-0.005}$\\ 
\textbf{L1544(DP)}$^{c}$ & prestellar core & 5.94$^{+2.74}_{-1.56} \times 10^{11}$ &
8.20$^{+3.78}_{-2.15} \times 10^{-12}$ & 2.86$^{+3.17}_{-1.47} \times 10^{12}$
 & 0.207$^{+0.248}_{-0.119}$\\
S1a$^{d}$ & PC clump & 1.96$^{+0.17}_{-0.15} \times 10^{12}$ & 7.05$\pm7.67 \times 10^{-11}$  & 8.9$\pm6.4\times 10^{12}$& 0.220$^{+0.160}_{-0.160}$ \\
S1b$^{d}$ & PC clump & 1.02$^{+0.11}_{-0.09} \times 10^{12}$& 1.39$\pm1.00 \times 10^{-11}$ & 6.6$\pm3.6\times 10^{12}$ & 0.155$^{+0.086}_{-0.085}$ \\
S2$^{d}$ & dark cloud &  8.75$^{+1.12}_{-1.04} \times 10^{11}$ & 5.90$\pm2.57 \times 10^{-11}$ &  4.6$\pm1.5 \times 10^{12}$ & 0.190$^{+0.067}_{-0.066}$ \\
TMC-1$^{e}$ & dark cloud  & 1.60$^{+0.11}_{-0.07} \times 10^{12}$& 
1.60$^{+0.11}_{-0.07} \times 10^{-10}$ &
36.5$^{+1.30}_{-1.30} \times 10^{12}$ & 0.044$^{+0.003}_{-0.002}$ \\
L1495B$^{a}$ & dark cloud & 3.8$\times 10^{11}$ & 3.16$\pm0.63\times 10^{-11}$& 2.7$\pm0.4 \times 10^{12}$ & 0.141$\pm{0.021}$\\ 
Lupus-1A$^{a}$ & dark cloud &  2.1$\times 10^{11}$ & 1.40$\pm0.28\times 10^{-11}$& 6.3$\pm0.9 \times 10^{12}$ & 0.033$\pm{0.005}$\\
\hline 
G+0.693$^{f}$ & GC cloud & 8.0$\pm 0.50\times 10^{12}$  & 6.0$\pm 1.0\times 10^{-11}$ & 17.2$\pm 0.3\times 10^{12}$ & 0.47$\pm0.03$ \\ 
G+0.633$^{f}$ & GC cloud & 2.6$\pm 0.13\times 10^{12}$  & 4.3$\pm 0.9\times 10^{-11}$ & 6.3$\pm 0.4\times 10^{12}$ & 0.41$\pm0.03$ \\ 
\botrule
\end{tabular*}
\footnotetext{Note: low-mass sources are listed in approximate order of evolutionary state. The massive Galactic Center (GC) clouds are listed separately. 

$^{a}$ Benzonitrile and HC$_7$N values are taken directly from \cite{2023A&A...677L..13A}. For the protostars L1527 and L483 the molecular H$_2$ column density values ($N\mathrm{(H_2)}$) come from \citep{2002A&A...389..908J} and \cite{2019A&A...625A.147A}, respectively. For the dark clouds L1495B and Lupus-1A these values come from \cite{2015A&A...577L...5A} (an error of 20$\%$ is assumed for all).
 
$^{b}$ The benzonitrile value for the very low luminosity object (VeLLO) MC27, also referred to as L1521F, is from \cite{2021NatAs...5..181B}. The $N\mathrm{(H_2)}$ measurement and associated error are from \cite{2014PhDT.......423C}. The HC$_7$N measurement is extracted based on Figure 3 in \cite{2021NatAs...5..181B}. 
 
$^{c}$ The benzonitrile and cyanopolyyne values at the dust peak (DP) of L1544 are from the GLUCOSE dataset, and we emphasize that only the column densities derived from redshifted component of the HC$_7$N profile was used in the comparison. The molecular H$_2$ column density for L1544(DP) is set to $7.2 \times 10^{22}$\,cm$^{-2}$, which has been scaled from the peak $N(\mathrm{H_2})$ obtained by \cite{2005ApJ...619..379C} to the radius of $\sim1,500$\,au or 9\,arcsec (i.e., half of the GBT beam size) using the prescription described in Section 5 of \cite{2016ApJ...830L...6J}.

 $^{d}$ The benzonitrile values for the sources in the Serpens Molecular Cloud -- S2, S1a and S1b -- are from \cite{2021NatAs...5..181B}. The HC$_7$N and $N\mathrm{(H_2)}$ measurements are from Table 3 in \cite{2013MNRAS.436.1513F}. The S1a and S1b objects show evidence of infall and are classified as `protocluster' (PC) clumps and are more massive than isolated cores and thus difficult to resolve at distances of $\sim436$\,pc ($\sim$10,000-14,000\,au spatial scales within the GBT beam). 
 
 $^{e}$ The benzonitrile and cyanopolyyne values for TMC-1 are from \cite{2021NatAs...5..181B} and \cite{2021NatAs...5..188L}, respectively. We use an H$_2$ column density of $1.0 \times 10^{22}$\,cm$^{-2}$ \citep{1987A&A...176..299C}. The column density is consistent with an independent measurement from \cite{2021A&A...655L...1C}. 
 
 $^{f}$ All values for the GC clouds were sourced directly from \cite{2026A&A...712A.128R}. The values for $N\mathrm{(H_2)}$ were taken from \cite{2008ApJ...678..245M} (G+0.693) and {\cite{2026A&A...713A.102S}} (G+0.633).
 }
\end{table}

\clearpage
\newpage 

{\noindent \Large \bf Methods}

\noindent  {\large \bf Observations:} The  100-m GBT is one of the only facilities that could have performed this study of benzonitrile in L1544, owing to the high spectral resolution of the VEGAS backend compared to other instruments that operate at similar frequencies (see Extended Data Figure\,\ref{fig:resolution}). The observations presented here were taken as part of the GLUCOSE Large Program through the time period from February 2022 to March 2024 (GBT22A-435) and from October 2024 to April 2025 (GBT24B-077). The Ka-band and Q-band receivers were used and configured so that for each of the four VEGAS intermediate frequencies, or IFs, there was 1.4-kHz spectral resolution across the 187.5-MHz bandwidth, which corresponds to a velocity resolution of 0.01 km\,s$^{-1}$ at 40\,GHz. The observations were carried out in on/off position-switched mode to achieve the best possible baselines. Pointing and focusing corrections were done every 1-2 hours, primarily with the bright millimeter quasar and standard calibrator 0319+4130. There were also science calibration scans done on 0319+4130 and Uranus every shift and/or every 12 hours, depending on the telescope scheduling block, to track the flux over the years of observing. Additionally, during the Q-band observations, we performed line calibration scans, namely, for each observing session we took two science scans on our main source (L1544) in the VEGAS configuration centered at 45.5675\,GHz in order to monitor the line fluxes of bright HC$_3$N and HC$_5$N lines. Typically, the antenna temperature accuracy even at these `high' frequencies did not vary by more than 10-20\% from the maximum. Therefore, we proceeded with each session without enacting surface correction measurements with the automatic out-of-focus holography used by the GBT. The full details of the observational set-up and calibration scans will be reported in the forthcoming survey paper. 

As a standardized approach to the data calibration and data reduction that enabled an accurate statistical comparison to previous work, we used the Python-based \texttt{GOTHAM Spectral Pipeline}  \citep{2025_software_Xue, 2025ApJS..281....9X}. Overall, the pipeline calibrated, Doppler corrected, baseline corrected, opacity corrected, main beam efficiency corrected, and then combined the spectrum. To run the pipeline, one  only inputs the name of the science target (L1544) and the channel widths (1430 Hz). Automatically, each on/off position switched integration is calibrated to the internal noise diodes, flagged for interference, corrected for Doppler tracking caused by Earth's rotation, baseline subtracted using an iterative technique, and then placed on an intensity scale corrected for atmospheric attenuation and telescope efficiencies. To do this last step, the pipeline directly pulls weather data from GBT's \texttt{CLEO} software to calculate the zenith opacity $\tau_0$ according to the time and frequency of the observations. The pipeline output Python NumPy array storage files (.npz format) with the reduced data for each observing session. These files were then combined together outside of the pipeline, which created a single, final spectra based on all sessions. We emphasize that this thorough standardized reduction method improved the final data product considerably (compared to previous reduction versions), maximizing the data retention and improving the signal-to-noise ratio (S/N).
A more detailed description of each reduction step can be found in Appendix A of \cite{2025ApJS..281....9X}. Overall, the final L1544 spectrum of the collected data used in this analysis (up until April 2025) spanned from 37170 -- 43015 MHz and noise levels were on average $\sim 18$\,mK (at the native resolution of 0.01 km\,s$^{-1}$), however the noise levels around the main lines of interest were consistently lower, $\sim8-10$\,mK. \\


\noindent {\large \bf Line Modeling and Fitting:} We used an MCMC Bayesian approach in conjunction with an LTE model to fit the data with the same method described by GOTHAM and ARKHAM (e.g., see \cite{2025ApJS..281....9X}). The modeled data were uniformly sampled to a resolution of 0.02\,km s$^{-1}$. Within the \texttt{molsim} program \cite{2024_software_McGuire}, a wrapper function used an MCMC sampler and the \texttt{emcee} package \citep{2013PASP..125..306F} to explore parameter space. The affine-invariant MCMC algorithm follows that of previous work \cite{2021NatAs...5..188L, 2021ApJ...910L...2L}. To examine benzonitrile, the required spectroscopic parameters for all transitions were collected from the CDMS catalog (\url{https://cdms.astro.uni-koeln.de};\citep{2001A&A...370L..49M, 2005JMoSt.742..215M, 2016JMoSp.327...95E}) and specifically from laboratory work detailed in \cite{1971JMoSt...8..211C, 1981ZNatA..36.1124F, 1988ZNatA..43..283V, 1989JMoSp.134..297W, 2008JMoSp.247..119W, 2018Sci...359..202M}. Line parameters, including the hyperfine structure, for HC$_5$N can also be found in the CDMS catalog. The original laboratory data are from \cite{1976JMoSp..62..175A} and \cite{2004JMoSp.225..145B}. For HC$_7$N, those line parameters are from the Jet Propulsion Laboratory (JPL) Molecular Spectroscopy catalog \citep{1998JQSRT..60..883P}. The dipole moment was taken from the extrapolation by  \cite{1978ApJ...219L.133K}. All line parameters for all HC$_5$N and HC$_7$N transitions in our data are listed in Extended Data Table\,\ref{tab:hcXnspectra}. Next, synthetic spectra were constructed and compared against the full observed spectrum. For benzonitrile in L1544, we constructed a single-component velocity model (see Figures\,\ref{fig:spectra} and\,\ref{fig:stack}). For the cyanopolyyne species HC$_5$N and HC$_7$N, a two-component velocity model was needed to reproduce the line emission (see Extended Data Figures\,\ref{fig:HC5N} and\,\ref{fig:HC7N}).

For benzonitrile, the LTE model assumed a single excitation temperature ($T_\mathrm{ex}$) to determine the column density ($N_\mathrm{col}$), while also simultaneously fitting the source size ($\theta_\mathrm{src}$), the {local-standard-of-rest} velocity ($v_\mathrm{LSR}$) and linewidth {(FWHM)}. To reduce degeneracies in line fitting for HC$_5$N and HC$_7$N, we fixed $\theta_\mathrm{src}$ to a large value (400 arcsec) and assumed that the emission filled the beam. $T_\mathrm{ex}$ and the FWHM were fit simultaneously to both components of HC$_5$N and HC$_7$N, while $v_\mathrm{LSR}$ and $N_\mathrm{col}$ are split into their `blue' and `red' components and fitted separately.
Uniform priors, with a set minimum and maximum range based on preliminary by-eye line fitting, were constructed for each parameter (see Extended Data Tables\,\ref{tab:modelparams} and\,\ref{tab:modelparams_HCXN} for ranges). Then, a posterior probability distribution for each parameter and their covariances was generated using 100 Markov chains (`walkers'). Within each chain there were multiple samples, each randomly drawn from within the parameter space. We chose 10,000 samples to ensure convergence for each species. The resulting best-fitting parameters from this MCMC analysis for benzonitrile, HC$_5$N and HC$_7$N are given in Extended Data Tables\,\ref{tab:modelparams} and\,\ref{tab:modelparams_HCXN}. The fitted results, both the best-fit value and the range of uncertainty, are represented by the 16$^\mathrm{th}$, 50$^\mathrm{th}$ and 84$^\mathrm{th}$ percentiles.\\ 

\noindent {\large \bf Results of LTE and MCMC Analysis:} The best-fitting LTE model constructed for benzonitrile using the \texttt{molsim} and MCMC method is shown in red in Extended Data Figure\,\ref{fig:full_LTE_model}. It was constructed using all available transitions observed in the $37170 - 43015$\,MHz frequency window. Within this range for our data, we found 34 individual lines ($>1$mK); however, we individually claimed as detections only 8 lines that had peaks above the noise ($\ge3\sigma(T_\mathrm{mb})$; Figure\,\ref{fig:spectra}). All lines were used to construct a stacked spectrum as well as a matched filter response, shown in Figure\,\ref{fig:stack}. 
This model slightly under-predicted the observed brightness, illustrating that either (or a combination of) low S/N of the individual benzonitrile lines or non-LTE effects affected the fit. This arose from assuming one excitation temperature for all transitions, which is a oversimplification, and therefore degeneracies occurred when we tried to match the intensities of all individual lines simultaneously. When some transitions were predicted to be weaker than the data at a single excitation temperature the column density could have been increased to better match the rest of the transitions. However, this can cause other transitions to appear too bright. This, the column density had to be lowered and the excitation temperature increased to provide a better fit. The MCMC procedure allowed us to explore these levers in a standardized way rather than having to manually adjust individual parameters. Still, manual checks were done to confirm the results of the MCMC fitting, and we concluded the posteriors were well sampled, as shown by the Gaussian distributions (with the exception of source size; Extended Data Figure\,\ref{fig:MCMC}), and provided robust best-fits.   

As expected, the largest source of error in fitting benzonitrile was the degeneracy in source size, $\theta_\mathrm{src}$, but still suggested that the emission fills the $\sim$18'' GBT beam (i.e., $\theta_\mathrm{src} \gg \theta_\mathrm{beam}$). We did attempt a separate run assuming a filling fraction of one (i.e., setting the source size to a large value of 400\,arcsec) and found no difference within errors for the other best-fit parameters. Follow-up observations that can map the extent of benzonitrile around L1544 would be needed to confirm its true spatial distribution and origin. By contrast, the high spectral resolution of our observations allowed for low uncertainties in the measurements of both the $v_\mathrm{LSR}$ ($\sim$0.03\%) and linewidth ($\sim$5\%), highlighting the importance of instruments like VEGAS on the GBT that can make these precise measurements.

Similarly, we used \texttt{molsim} to model the HC$_5$N and HC$_7$N profiles within the GLUCOSE dataset for further comparison to the bulk carbon-chain inventory. We used three individual J transitions to fit for HC$_5$N (Extended Data Figure\,\ref{fig:HC5N}) and six individual J transitions to fit for HC$_7$N (Extended Data  Figure\,\ref{fig:HC7N}). The hyperfine components of these lines were unresolved within a single channel or $< 0.01$ km s$^{-1}$ of each other for HC$_7$N and within $\leq 0.07$\,km\,s$^{-1}$ for the HC$_5$N lines. We stress that it was critical to use the hyperfine spectral line catalogs when performing the LTE fit so that we could accurately match the modeled $v_\mathrm{LSR}$. Two intensity peaks were modeled well by two distinct velocity components, referred to as the redshifted and blueshifted components. The line parameters and the peak line intensities ($T_\mathrm{mb}$) and the noise level of the data ({$\sigma(T_\mathrm{mb}$)}) are listed in Extended Data Table\,\ref{tab:hcXnspectra}. To help reduce the degeneracy while fitting for another velocity component, we assumed that the emission filled the beam and fixed the source size to 400\,arcsec. The FWHM and the excitation temperature of the two components are also fixed, so they would be solved for the same value. Therefore, more complicated variations in line asymmetries (also seen by \cite{2023ApJ...944..208B}) may not be captured by our simple two-component model, which could exacerbate non-LTE effects. Uniform and Gaussian likelihoods were constructed based on preliminary by-eye line fitting and and initial MCMC runs. The results of the fit are shown in Extended Data Table\,\ref{tab:modelparams_HCXN}. As one may expect, the column density, $N_\mathrm{col}$, fitted for the brighter redshifted component for both species was constrained well, while the weaker blueshifted component was  poorly constrained due to the non-Gaussian posteriors (see Extended Data Figures\,\ref{fig:MCMC_HC5N} and\,\ref{fig:MCMC_HC7N}). Still, the best-fitting column density ratio for the redshifted components ($N_\mathrm{col,red}$(HC$_5$N)/$N_\mathrm{col,red}$(HC$_7$N) $\sim 5$) is consistent with the previous study by \cite{2023ApJ...944..208B} who used non-LTE radiative transfer methods to find $N$(HC$_5$N)/$N$(HC$_7$N) $\sim4-7$. When comparing abundances with benzonitrile in Table\,\ref{tab:comparison}, we used only the red-shifted component column density value, as this component matched will with regard to velocity. 

The characterization of blueshifted components in HC$_5$N and HC$_7$N suggests that there could be a blueshifted component for benzonitrile below our detection limit. So, while we do not observe this component directly (or above $5\sigma$ in a stack), we place a $3\sigma$ upper limit on the column density while assuming the same LTE parameters ($T_\mathrm{ex}$, FWHM and $\theta_\mathrm{src}$) found in the MCMC fitting for the red-shifted component. We find $N_\mathrm{col,blue}$(c-C$_6$H$_5$CN)$ < 2.15 \times 10^{11}$\,cm$^{-2}$, which is a factor of $\sim3$ lower than the red-shifted value ($N_\mathrm{col,red}$(c-C$_6$H$_5$CN)$ = 5.94^{+2.74}_{-1.56} \times 10^{11}$\,cm$^{-2}$; Table\,\ref{tab:comparison}). In accordance to what has been previously seen by \cite{2023A&A...677L..13A}, a drop in abundance of HC$_7$N should correlate to a decrease in abundance of benzonitrile. Indeed, we did find this to be true, with a similar drop in abundance (factor of $\sim3$) when comparing each component of HC$_7$N from our \texttt{molsim} fits: $N_\mathrm{col,blue}$(HC$_7$N)$ = 0.932^{+4.215}_{-0.749} \times 10^{12}$\,cm$^{-2}$ versus $N_\mathrm{col,red}$(HC$_7$N )$ = 2.86^{+3.17}_{-1.47} \times 10^{12}$\,cm$^{-2}$. We are hesitant to make further comparisons of HC$_7$N abundances between the redshifted and blueshifted components, however, because the parameter space for $N_\mathrm{col,blue}$(HC$_7$N) was, again, unconstrained due to the non-Gaussian posterior distribution, which produced larger uncertainties. \\


\noindent {\large \bf Non-thermal Linewidth Analysis:} Here we discuss details of Figure\,\ref{fig:vlsr}, in which the sonic Mach number ($\mathcal{M} = \sigma_\mathrm{nt}$/$c_\mathrm{s}$) is plotted against the local-standard-of-rest velocity, $v_\mathrm{LSR}$, for several different molecules observed toward the dust peak of L1544. 

Molecular lines broaden due to the innate thermal motion of the molecule as well as non-thermal gas motions due to effects such as turbulence. The non-thermal velocity dispersion, $\sigma_\mathrm{nt}$, was estimated using the observed velocity dispersion, $\sigma_\mathrm{obs}$, and the thermal support, $\sigma_\mathrm{th}$: 

\begin{equation}
    \sigma_\mathrm{nt} = \sqrt{\sigma_\mathrm{obs}^{2}- \sigma_\mathrm{th}^2},
\end{equation} where $\sigma_\mathrm{obs}$ was calculated from the measured Full Width at Half Maximum (or FWHM) of the Gaussian fit to the linewidth: \begin{equation}
    \sigma_\mathrm{obs} = \frac{\mathrm{FWHM}}{ \sqrt{8\ln{2}}}, 
\end{equation} and $\sigma_\mathrm{th}$ was calculated directly by: \begin{equation}
    \sigma_\mathrm{th} = \sqrt{\frac{k_\mathrm{B}T_\mathrm{kin}}{m_\mathrm{obs}}}, 
\end{equation} where $k_\mathrm{B}$ is the Boltzmann constant, $T_\mathrm{kin}$ is the gas kinetic temperature (set to 10\,K in this analysis) and $m_\mathrm{obs}$ is the mass of the observed molecule \citep{1991ApJ...372L..95M}. For benzonitrile, the linewidth from the MCMC fitting was {$0.092^{+0.012}_{-0.010}$\, km\,s$^{-1}$} and the mass used is 103 a.m.u. (atomic mass units). For the HC$_5$N and HC$_7$N lines with similar masses (75 a.m.u. and 99 a.m.u., respectively) we fit separate J level transitions from the GLUCOSE dataset. The linewidths from that MCMC fitting are listed in Extended Data Table\,\ref{tab:modelparams_HCXN}. The observed line shapes are reproduced well by two Gaussian model profiles (see Extended Data Figures\,\ref{fig:HC5N} and\,\ref{fig:HC7N}).

Now, to show the effect of $\sigma_\mathrm{nt}$ we normalize it by the sound speed in a cloud,

\begin{equation}
    c_\mathrm{s} = \sqrt{\frac{k_\mathrm{B}T_\mathrm{kin}}{\mu_\mathrm{p} m_\mathrm{H}}}
\end{equation} where $\mu_\mathrm{p}$ is the mean molecular weight per free particle (2.351 a.m.u.; \cite{2026PASP..138d3001S}) and $m_\mathrm{H}$ is the mass of the hydrogen atom.

For Figure\,\ref{fig:vlsr}, we assumed 10\,K for all gas tracers, but this is a vast simplification. For the densest parts of L1544 temperatures can reach down to $\sim 6$\,K. If instead we assume $T_\mathrm{kin} = 6$\,K this would shift all y-axis values in the positive direction by a factor of $\sim2$ and all tracers (with the exception of N$_2$H$^+$ 4-3, which is likely tracing a warmer layer of gas anyway) remain subsonic. \\










\newpage

\noindent { {\large \bf Data Availability:} }

\noindent The raw datasets (Project Codes 22A-435 and 24B-077) analyzed in this paper are available on the internal Green Bank Observatory archive and can be requested for download via the helpdesk of the National Radio Astronomy Observatory (\url{https://help.nrao.edu/}). The full, calibrated and reduced data for the GLUCOSE survey will be released in a forthcoming publication and is available on request to the corresponding author. \\

\noindent { {\large \bf Code Availability:} } 

\noindent The raw data can be reduced using the open source \texttt{GOTHAM Spectral Pipeline} \cite{2025_software_Xue}, which can be found at \url{https://github.com/cixue/gotham-spectral-pipeline}. The \texttt{molsim} software \cite{2024_software_McGuire} used in the MCMC and stacking analysis is available via GitHub at \url{https://github.com/bmcguir2/molsim}. \\ 

\noindent { {\large \bf Contributions:} }

\noindent  {S. Scibelli is the principal investigator of the GLUCOSE survey, manages the project, performed the observations, analyzed the data and wrote the manuscript. P. C. and B. M. provided extensive feedback and instruction on the survey design and paper structure and provide comments throughout the writing process. 
C. X. wrote the data reduction pipeline used to produce the final data product as well as the modeling scripts used in the radiative transfer analysis. S. Spezzano, J. F. A., A. M., I. J. -S., B. K., A. P., D. Q., G. P., L. C., R. T. G., Y. S., A. I. V., and Y. P. are all survey members that contributed to the original GLUCOSE design and thus to the acquisition of the data and also provided comments to the manuscript. A. R. provided additional feedback on the manuscript, including data interpretation and presentation. 
\\
}

\noindent { {\large \bf Competing Interests Statement:} }

\noindent  {
The authors declare no competing interests. \\
}

\noindent { {\large \bf Corresponding author} }

\noindent  {
Correspondence to S. Scibelli\\
}

\bmhead{Acknowledgments}
We thank the anonymous reviewers who helped improve the quality of this manuscript. We acknowledge that the National Radio Astronomy Observatory and the Green Bank Observatory (GBO) are facilitates of the National Science Foundation operated under cooperative agreement by Associated Universities, Inc. We thank the GBO operators and staff for their assistance and recognize that this work is based on observations carried out with the 100m Green Bank Telescope (projects GBT22A-435 and GBT24B-077).\\

\bmhead{Funding}
S. Scibelli carried out this work while funded as a Jansky Fellow of the National Radio Astronomy Observatory. P. C. and Silvia Spezzano acknowledge the financial support of the Max Planck Society. R. T. G. thanks the National Science Foundation for funding through the Astronomy \& Astrophysics program (grant number 2206516). A. I. V. is supported via the Project FEUZ-2025-0003. J. F. A. thanks RIKEN Special Post-doctoral Researcher Program (Fellowships) for financial support. I. J. -S. and A. M. acknowledge funding from the ERC grant OPENS (GA N. 101125858) funded by the European Union, and from grant PID2022-136814NB-I00 funded by the Spanish Ministry of Science, Innovation and Universities / State Agency of Research, MICIU/AEI/10.13039/501100011033, and by ERDF/EU. This work is supported by ERC grant OPENS, GA No. 101125858, funded by the European Union. Views and opinions expressed are however those of the authors only and do not necessarily reflect those of the European Union or the European Research Council Executive Agency. Neither the European Union nor the granting authority can be held responsible for them.\\

\clearpage
\newpage


\noindent \textbf{\Large Extended Data} \\

\renewcommand{\tablename}{Extended Data Table}
\renewcommand{\figurename}{Extended Data Figure}
\setcounter{figure}{0} 
\setcounter{table}{0}  

\begin{figure}[tbh]
\centering
\includegraphics[width=1.0\textwidth]{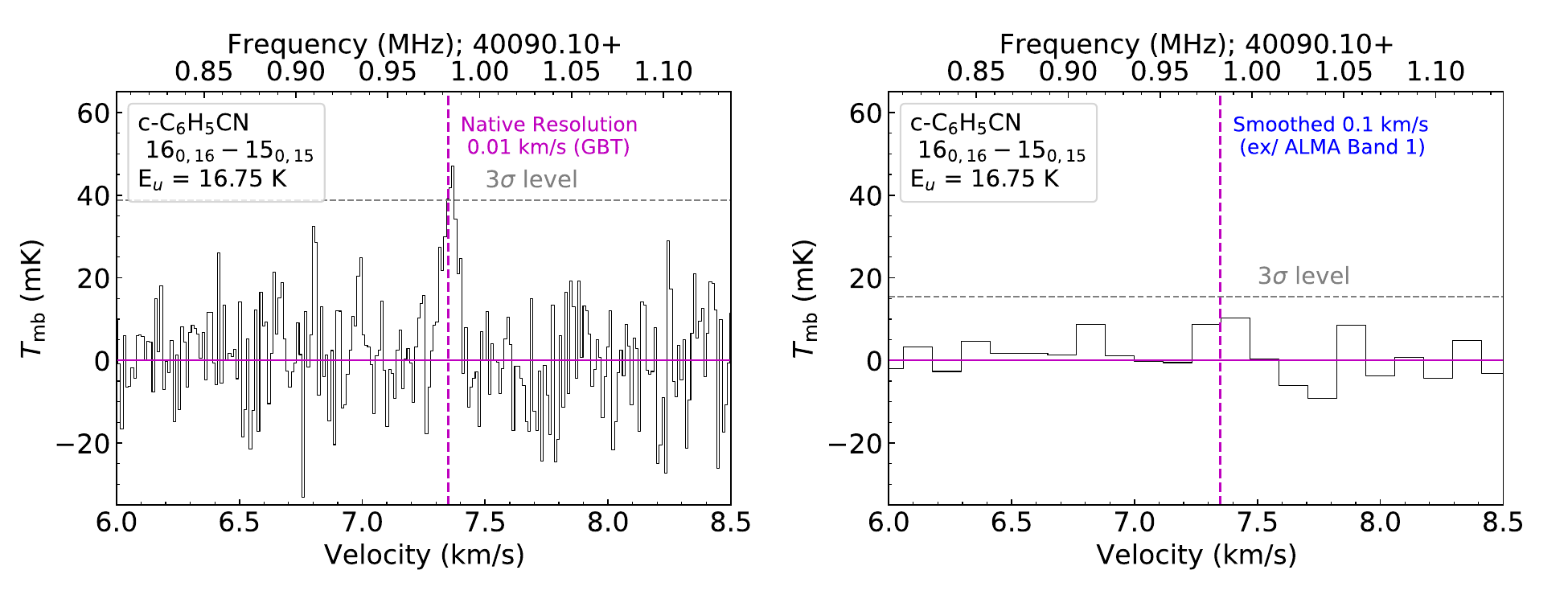}
\caption{A comparison of the spectral resolution needed to resolve the c-C$_6$H$_5$CN $16_{0,16} - 15_{0,15}$ line at 40090.9110\,MHz. Left: the spectra from the GBT's VEGAS backend, at 0.01 km\,s$^{-1}$. Right: the spectra when smoothed to a coarser resolution of 0.1 km\,s$^{-1}$, which is typical (or a factor of a few worse) for other telescopes at these wavelengths, including ALMA Band 1.  }\label{fig:resolution}
\end{figure}

\begin{figure}[tbh]
\centering
\includegraphics[width=1.0\textwidth]{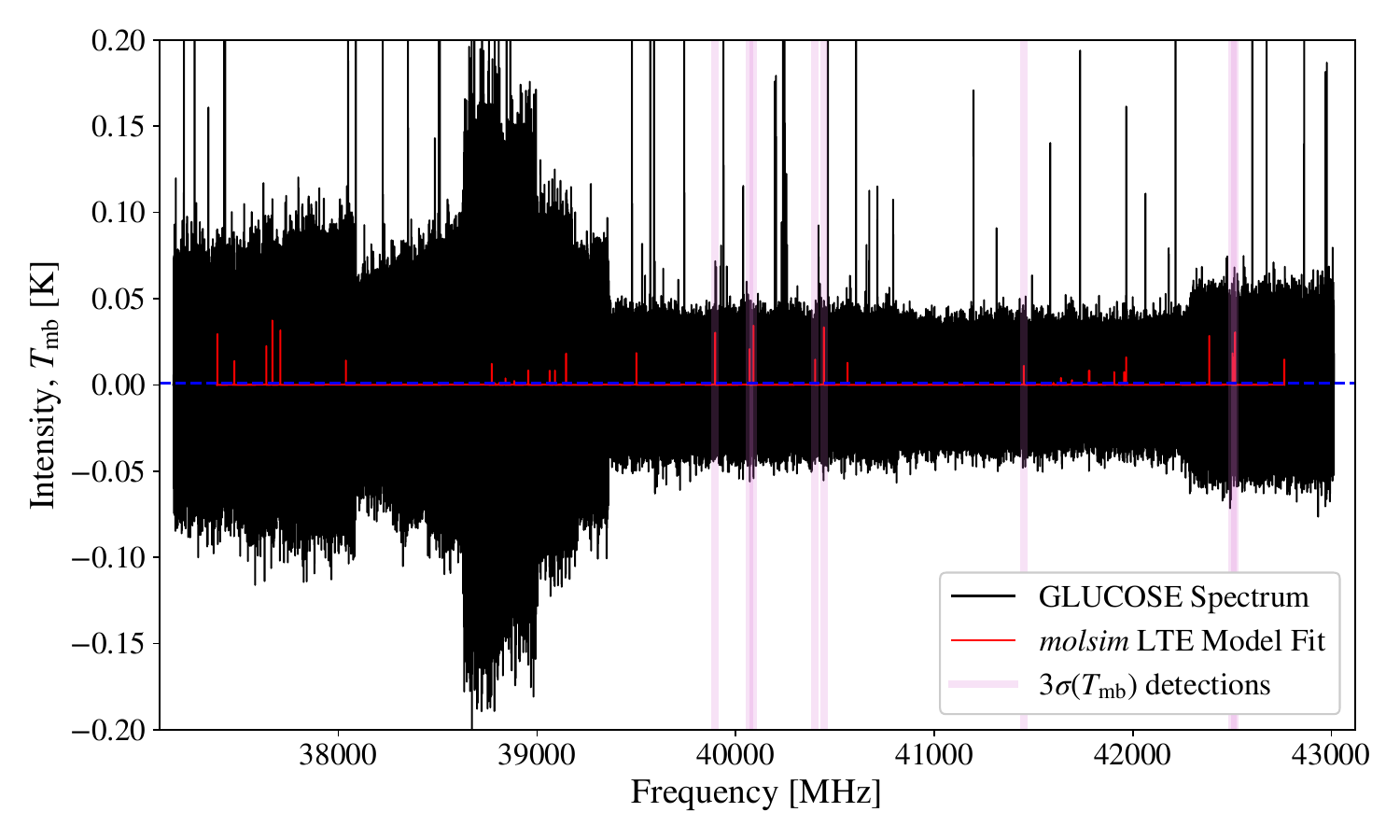}
\caption{Observed spectrum in black from GLUCOSE observations completed in the $37170 - 43015$\,MHz range. The data have been uniformly sampled to a resolution of 0.02\,km s$^{-1}$. Overlaid in red are the synthetic spectra from the \texttt{molsim} LTE model. The individually identified transitions with significance {$\ge3\sigma(T_\mathrm{mb})$} are highlighted by the vertical pink bars. These detections come from the less noisy chunks of the spectrum. We note, however, that for lines predicted to be similarly as bright, they are detected but fall below the {$\ge3\sigma(T_\mathrm{mb})$} cutoff. All transitions above 1mK (dashed blue horizontal line) are presented in the stacking analysis in Figure 3 in the main text and are used in the MCMC fit (Extended Data Table 1). }\label{fig:full_LTE_model}
\end{figure}

\newpage 
\clearpage 

\begin{table}[tbh]
\caption{Priors and best-fit Parameters for Benzonitrile fit to L1544 from MCMC Analysis}\label{tab:modelparams}
\begin{tabular*}{\textwidth}{@{\extracolsep\fill}lcccccccccc}
\toprule%
&  {$\theta_\mathrm{src}$ [arcsec]} & Log $N_\mathrm{col}$ [cm$^{-2}$] & $v_\mathrm{LSR}$ [km s$^{-1}$]& $T_\mathrm{ex}$ [K] & FWHM [km s$^{-1}$] \\ %
\midrule
\vspace{1mm}
\textbf{Priors:} & U$\{0.0, 250.0\}$ &  U$\{10.0, 13.0\}$ & U$\{5.0, 10.0\}$ & U$\{4.0, 15.0\}$  & U$\{0.02, 1.0\}$ \\ 
\hline  
\textbf{Best-fits: }& 118$^{+89}_{-84}$ &  11.77$^{+0.19}_{-0.11}$ & 7.354$^{+0.004}_{-0.004}$ & 7.11$^{+1.39}_{-1.08}$ & 0.092$^{+0.012}_{-0.010}$ \\                       
\botrule
\end{tabular*}
\footnotetext{U$\{\mathrm{min,max}\}$ denotes a uniform distribution with a minimum (min) and maximum (max). The quoted uncertainties represent the 16th and 84th percentiles. }
\end{table}

\begin{figure}[tbh]
\centering
\includegraphics[width=0.9\textwidth]{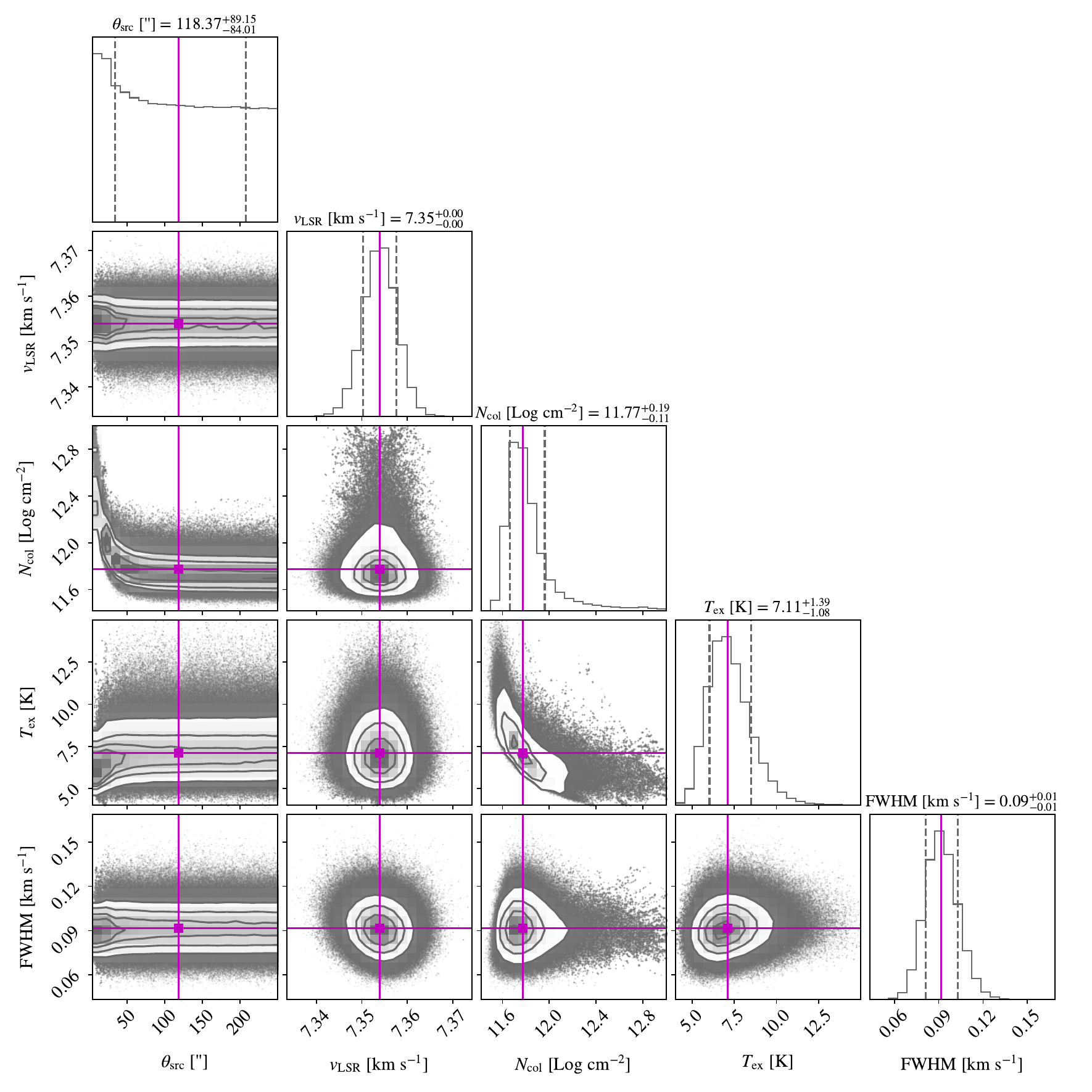}
\caption{Corner plots from the MCMC analysis show the parameter covariances and marginalized posterior distributions for benzonitrile toward L1544. The 16$^\mathrm{th}$, 50$^\mathrm{th}$ and 84$^\mathrm{th}$ confidence intervals are shown as vertical dashed lines. }\label{fig:MCMC}
\end{figure}


\begin{figure}[tbh]
\centering
\includegraphics[width=0.94\textwidth]{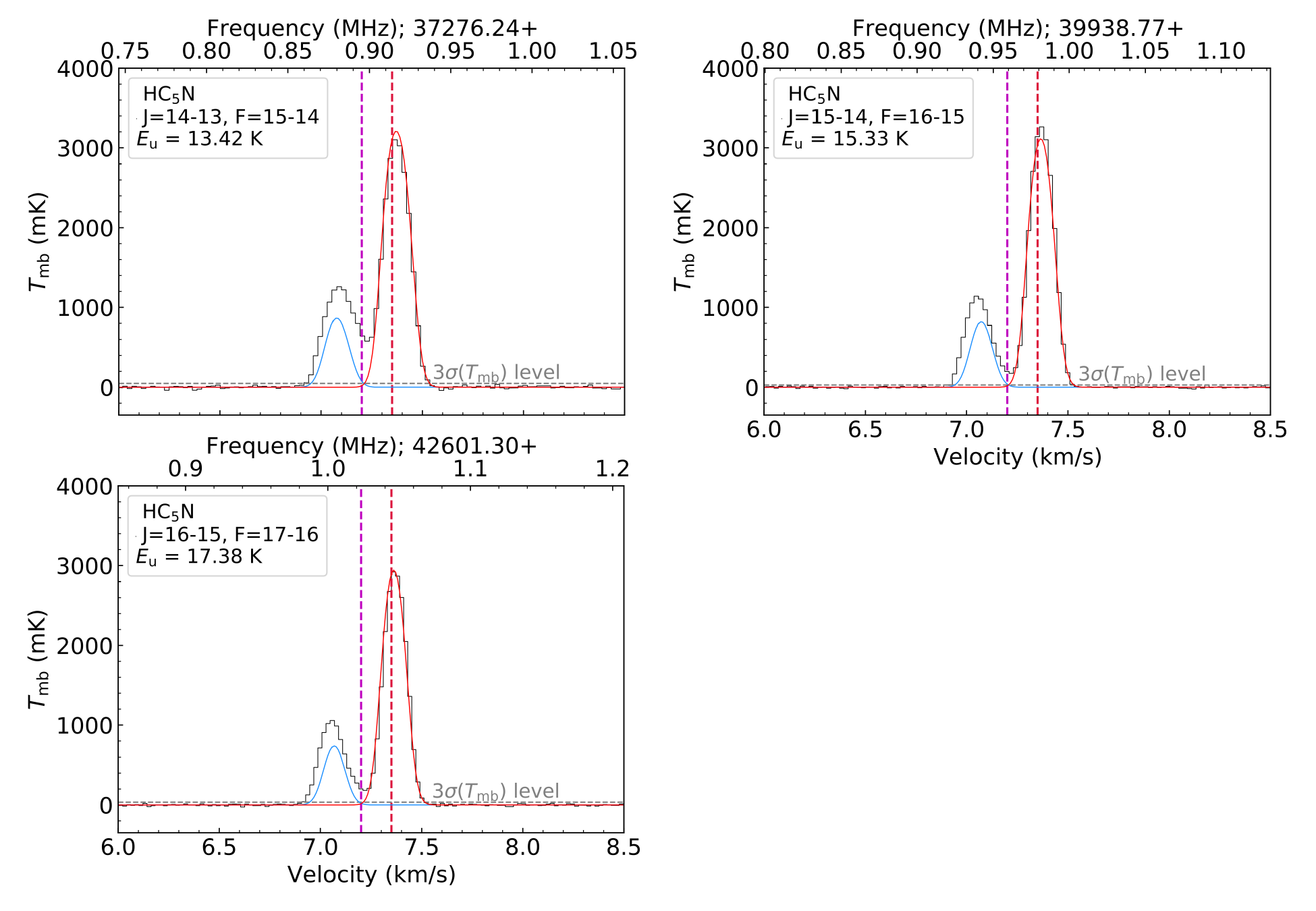}
\caption{Line profiles of HC$_5$N from the GLUCOSE dataset, taken toward the dust peak of L1544 with the GBT. All spectra are hanning smoothed by two channels, representing a spectral resolution of $\Delta \mathrm{v} \sim 0.02$\,km\,s$^{-1}$. The detection {limit threshold of 3$\sigma(T_\mathrm{mb}$)} is plotted as a grey horizontal line. The {purple and red vertical dashed lines are at the systemic velocity of L1544,  $v_\mathrm{LSR} = 7.2$\,km\,s$^{-1}$, and at the red-shifted velocity of $v_\mathrm{LSR} = 7.35$\,km\,s$^{-1}$, respectively}. Overlaid as blue and red curves are the modeled LTE fit from \texttt{molsim} for the blueshifted and redshifted components of the line, respectively. }\label{fig:HC5N}
\end{figure}

\begin{figure}
\centering
\includegraphics[width=0.94\textwidth]{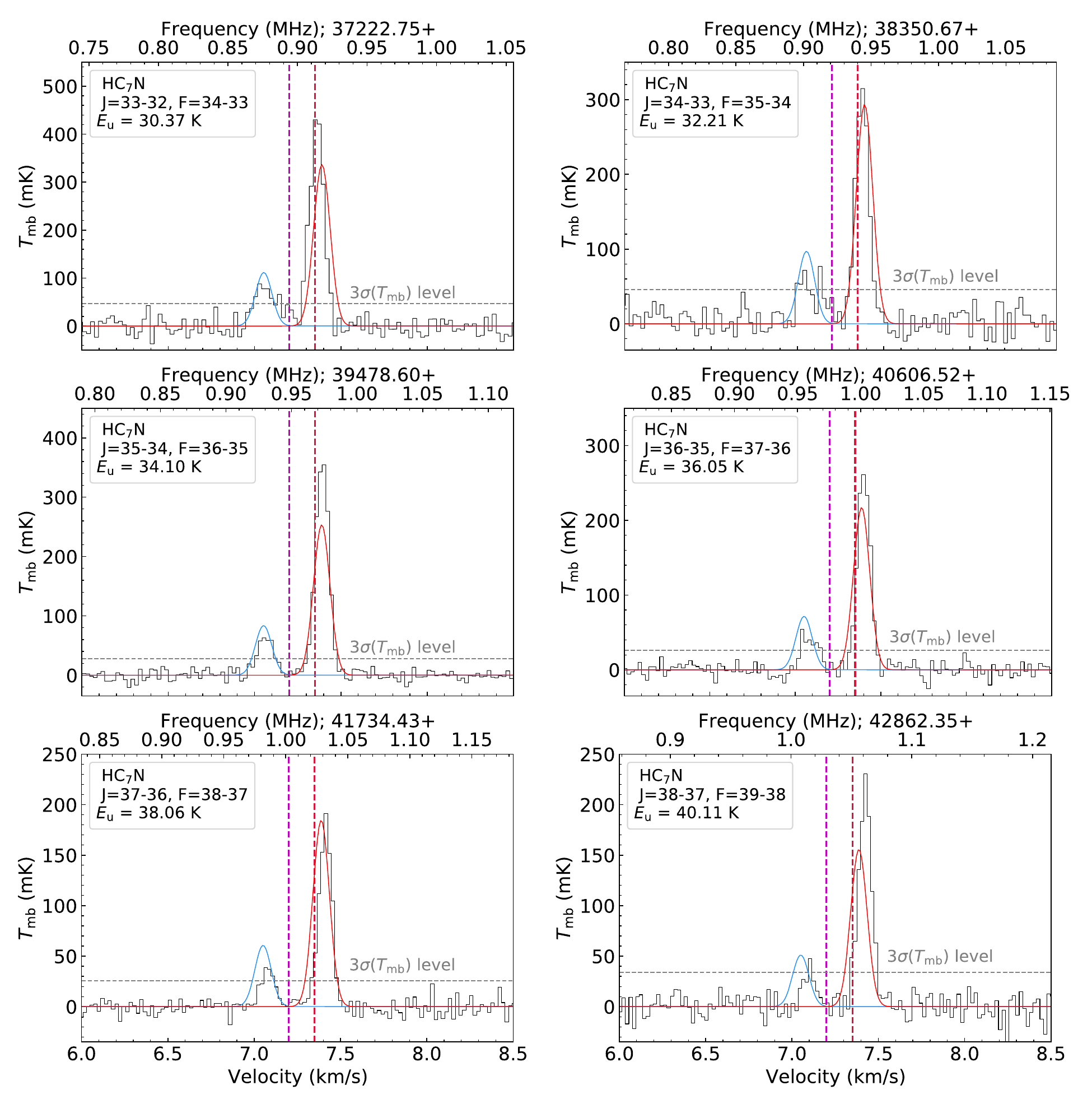}
\caption{Line profiles of HC$_7$N from the GLUCOSE dataset, taken toward the dust peak of L1544 with the GBT. All spectra are hanning smoothed by two channels, representing a spectral resolution of $\Delta \mathrm{v} \sim 0.02$\,km\,s$^{-1}$. The detection {limit threshold of 3$\sigma(T_\mathrm{mb}$)} is plotted as a grey horizontal line. The {purple and red vertical dashed lines are at the systemic velocity of L1544,  $v_\mathrm{LSR} = 7.2$\,km\,s$^{-1}$, and at the redshifted velocity of $v_\mathrm{LSR} = 7.35$\,km\,s$^{-1}$, respectively}. Overlaid as blue and red curves are the modeled LTE fit from \texttt{molsim} for the blueshifted and redshifted components of the line, respectively. }\label{fig:HC7N}
\end{figure}

\begin{table} 
\caption{Cyanopolyyne transitions}\label{tab:hcXnspectra}
\setlength{\tabcolsep}{3pt}
\begin{tabular*}{\textwidth}{@{\extracolsep\fill}lcccccccccccccc}
\toprule%
 & \multicolumn{2}{@{}c@{}}{Transition} & Frequency & $E_\mathrm{u}/k_\mathrm{B}$ & $A_\mathrm{ul}$ & $g_u$ & $T_\mathrm{mb}$(blue)$^{1}$ & $T_\mathrm{mb}$(red)$^{1}$ & {$\sigma(T_\mathrm{mb}$)} \\ %
 Molecule & $J' - J''$ & $F' - F''$ & [MHz] & [K] &  [s$^{-1}$] & &  [mK] & [mK]  &  [mK]  \\
\midrule
HC$_5$N &  $14-13$ & $13-12$ & 37276.9799(1.0E-4)  & 13.4 & 5.43E-06& 27   &  \\
  &   & $14-13$ & 37276.9849(1.0E-4) & 13.4 & 5.43E-06 & 29      \\ %
  &     & $15-14$ & 37276.9888(1.0E-4) & 13.4 & 5.46E-06 & 31   &   1260 & 3100 & 16.0 \\  

&  $15-14$ & $14-13$ & 39939.5699(1.0E-4)  & 15.3 & 6.70E-06 & 29   &   \\
&          & $15-14$ & 39939.5743(1.0E-4)  & 15.3 & 6.70E-06 & 31   &   \\
&          & $16-15$ & 39939.5777(1.0E-4)  & 15.3 & 6.73E-06 & 33 & 1140 & 3260 & 9.42\\

&  $16-15$ & $15-14$ & 42602.1490(1.0E-4)  & 17.4 & 8.15E-06 & 31   & \\
&         & $16-15$ & 42602.1529(1.0E-4)  & 17.4 & 8.15E-06 & 33   & \\
&         & $17-16$ & 42602.1559(1.0E-4)  & 17.4 & 8.18E-06 & 35   &  1060 & 2920 & 11.7 \\


 HC$_7$N &  $33-32$ & $32-31$ & 37223.4938(0.0516) & 30.4 & 7.39E-06 & 65 &  \\
 &   & $33-32$ & 37223.4946(0.0516)& 30.4 & 7.39E-06 & 67 &  \\
 &   & $34-33$ & 37223.4953(0.0516)& 30.4 & 7.39E-06 & 69 &  87.7 & 430 & 15.7\\

&  $34-33$ & $33-32$ & 38351.4433(0.0570) & 32.2 &  8.08E-06 & 67 &  \\
 & &  $34-33$ & 38351.4440(0.0570) & 32.2 &  8.08E-06 & 69 &  \\
 & &  $35-34$ & 38351.4446(0.0570) & 32.2 &  8.09E-06 & 71 & 76.8 & 315 & 15.3  \\
  
 & $35-34$ & $34-33$ & 39479.3896(0.0626)  & 34.1 & 8.82E-06 & 69   & \\ 
&    & $35-34$ & 39479.3903(0.0626)  & 34.1 & 8.82E-06 & 71   &  \\ 
&    & $36-35$ & 39479.3909(0.0626)  & 34.1 & 8.83E-06 & 73   & 63.0 & 355 & 9.15 \\ 


&  $36-35$ & $35-34$ & 40607.3326(0.0687)  & 36.1 & 9.60E-06 & 71   & \\ 
&    & $36-35$ & 40607.3333(0.0687)  & 36.1 & 9.60E-06 & 73   &  \\ 
&    & $37-36$ & 40607.3338(0.0687)  & 36.1 & 9.61E-06 & 75  & 54.0 & 261 & 8.75 \\ 


&  $36-35$ & $35-34$ & 41735.2723(0.0751) & 38.1 &1.04E-05 & 73   & \\ 
&    & $36-35$ & 41735.2729(0.0751) & 38.1 & 1.04E-05 & 75   &  \\ 
&    & $37-36$ & 41735.2735(0.0751) & 38.1 & 1.04E-05& 77   & 38.7 & 191 & 8.50 \\

&  $38-37$ & $37-36$ & 42863.2086(0.0818)  & 40.1 & 1.13E-05 & 75 &\\
&    & $38-37$ & 42863.2091(0.0818)  & 40.1 & 1.13E-05 & 77   &  \\ 
&    & $39-38$ & 42863.2096(0.0818)  & 40.1 & 1.13E-05 & 79   &  47.5 & 231 & 11.3  \\ 


\botrule
\end{tabular*}
\footnotetext{Line parameters include quantum numbers, frequencies (in MHz), upper state energies, $E_\mathrm{u}/k_\mathrm{B}$, spontaneous emission coefficients, $A_\mathrm{ul}$, and upper state degeneracies, $g_u$. {Observed parameters include $T_\mathrm{mb}$(blue) and $T_\mathrm{mb}$(red) as the main beam line brightness temperatures for the blueshifted and redshifted components, respectively. The standard deviation of the noise calculated in a line-free region of the spectrum is $\sigma$($T_\mathrm{mb}$).}  
Do note that before the fitting, spectra were hanning smoothed by two channels, representing a spectral resolution of $\Delta$v $\sim$ 0.02 km\,s$^{-1}$. Numbers in parentheses denote 1$\sigma$ uncertainties in unit of the last quoted digit. }
\footnotetext[1]{Indicates blended hyperfine components, where $T_\mathrm{mb}$ is the peak value of the observed feature. }

\end{table}



\begin{table}[tbh]
\caption{Priors and best-fit Parameters for HC$_5$N and HC$_7$N fit to L1544 from MCMC Analysis}\label{tab:modelparams_HCXN}
\begin{tabular*}{\textwidth}{@{\extracolsep\fill}lcccccccccc}
\toprule%
&  {$\theta_\mathrm{src}$ } & Log $N_\mathrm{col, blue}$  & Log $N_\mathrm{col, red}$ & $v_\mathrm{LSR, blue}$& $v_\mathrm{LSR, red}$  & $T_\mathrm{ex}$  & FWHM \\ %
 & [{arcsec}] &[cm$^{-2}$]  &[cm$^{-2}$]& [km s$^{-1}$] & [km s$^{-1}$]  &  [K] & [km s$^{-1}$]   \\
\midrule
\vspace{1mm}
{HC$_5$N} \\
\hline
\textbf{Priors:} & [400] &  U$\{12.0, 14.0\}$ &  U$\{12.0, 14.0\}$ & G$\{7.05,0.05\}$  & G$\{7.35,0.05\}$ & U$\{3, 15.0\}$  & U$\{0.01, 0.5\}$  \\ 
\hline  
\textbf{Best-fits: }& [400]  &  12.38$^{+1.11}_{-1.00}$ & 13.17$^{+0.22}_{-0.26}$  & 7.046$^{+0.054}_{-0.057}$ & 7.340$^{+0.005}_{-0.005}$ & 7.07$^{+2.86}_{-1.00}$ & 0.105$^{+0.015}_{-0.013}$ \\   
\hline
\vspace{1mm}
{HC$_7$N} \\
\hline
\textbf{Priors:} & [400]  &  U$\{11.0, 13.0\}$ &  U$\{11.0, 13.0\}$ & G$\{7.05,0.05\}$  & G$\{7.35, 0.05\}$ & U$\{3, 15.0\}$  & U$\{0.01, 0.5\}$ \\ 
\hline  
%
\textbf{Best-fits: }& [400] &  11.97$^{+0.74}_{-0.71}$ & 12.46$^{+0.32}_{-0.31}$  & 7.047$^{+0.055}_{-0.058}$ & 7.384$^{+0.007}_{-0.006}$ & 8.98$^{+2.65}_{-1.62}$ & 0.111$^{+0.019}_{-0.014}$ \\  
\botrule
\end{tabular*}
\footnotetext{U$\{\mathrm{min,max}\}$ denotes a uniform distribution with a minimum (min) and maximum (max). G$\{\mathrm{\mu, \sigma}\}$ denotes a Gaussian distribution with mean, $\mathrm{\mu}$, for a fixed standard deviation, $\mathrm{\sigma}$. The quoted uncertainties represent the 16th and 84th percentiles. The source size, $\theta_\mathrm{src}$, here is fixed at 400\,arcsec. }
\end{table}

\begin{figure}[tbh]
\centering
\includegraphics[width=1\textwidth]{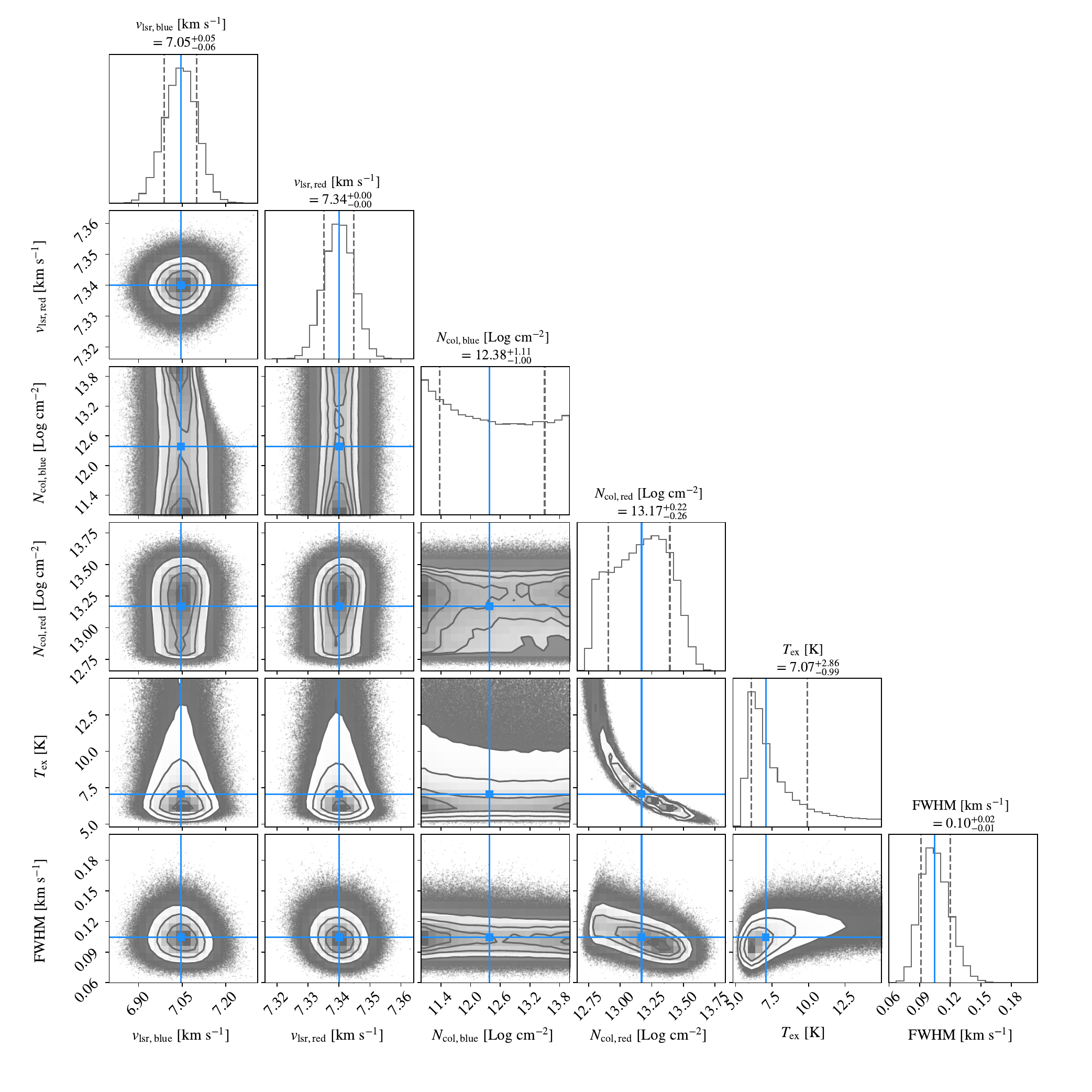}
\caption{Corner plots from the MCMC analysis show the parameter covariances and marginalized posterior distributions for HC$_5$N toward L1544, fitting for two velocity components and assuming a fixed source size (400\,arcsec). The 16$^\mathrm{th}$, 50$^\mathrm{th}$ and 84$^\mathrm{th}$ confidence intervals are shown as vertical dashed lines. }\label{fig:MCMC_HC5N}
\end{figure}

\begin{figure}[tbh]
\centering
\includegraphics[width=1\textwidth]{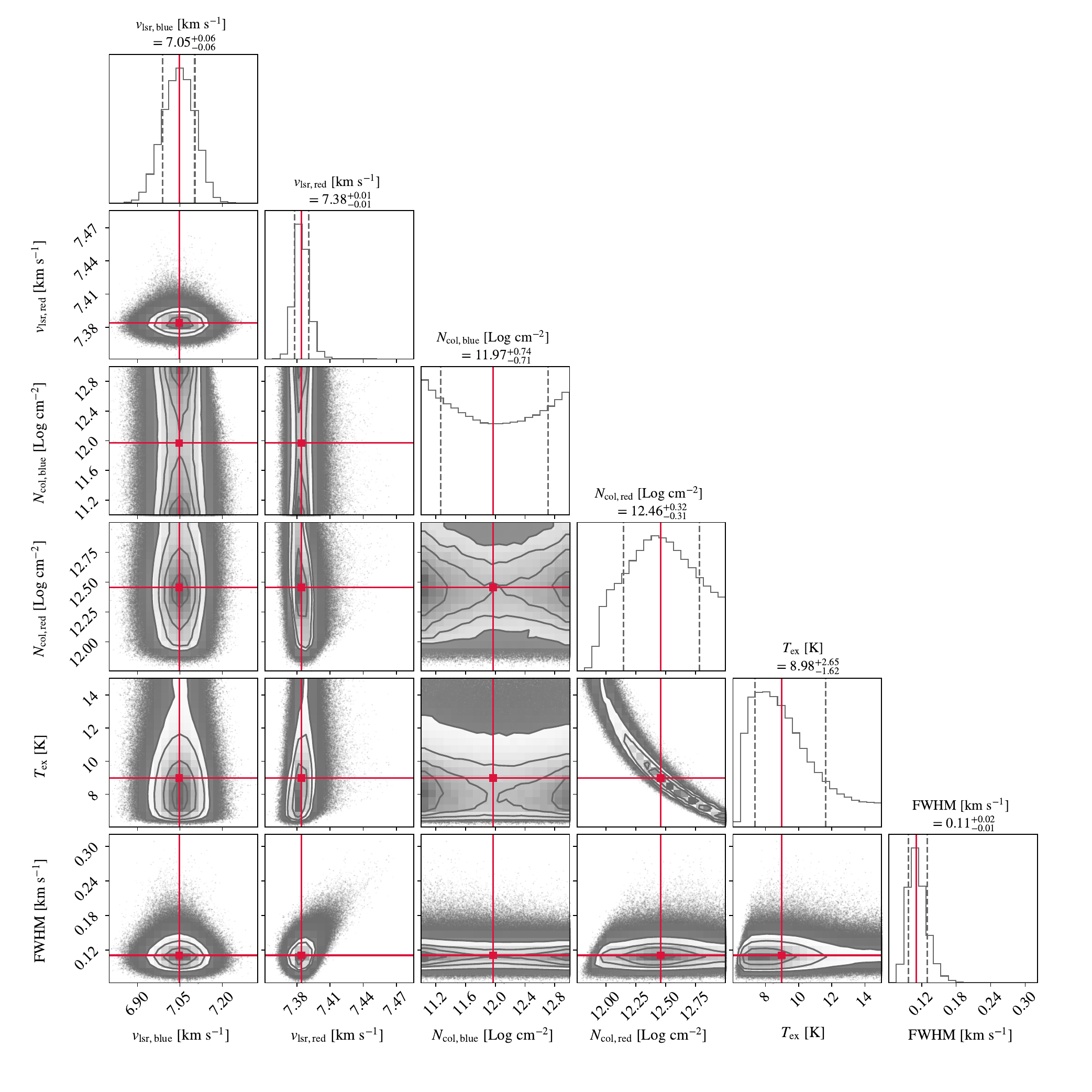}
\caption{Corner plots from the MCMC analysis show the parameter covariances and marginalized posterior distributions for HC$_7$N toward L1544, fitting for two velocity components and assuming a fixed source size (400\,arcsec). The 16$^\mathrm{th}$, 50$^\mathrm{th}$ and 84$^\mathrm{th}$ confidence intervals are shown as vertical dashed lines. }\label{fig:MCMC_HC7N}
\end{figure}



\clearpage
\newpage

\end{document}